\documentclass[twocolumn]{aastex701}

\def\lapp{\ifmmode\stackrel{<}{_{\sim}}\else$\stackrel{<}{_{\sim}}$\fi}
\def\gapp{\ifmmode\stackrel{>}{_{\sim}}\else$\stackrel{>}{_{\sim}}$\fi}
\usepackage{graphicx}
\usepackage{multirow}
\usepackage{subcaption}
\usepackage{color}
\usepackage{amsmath}
\usepackage{soul}
\usepackage{hyperref}
\usepackage{lineno}
\usepackage{longtable}
\usepackage{tabularx}
\usepackage{array}
\usepackage{float}
\usepackage{mathrsfs}
\usepackage{natbib}
\usepackage{multirow}
\def\footnoterule{\hrule width 0.35\textwidth \vspace*{0.1cm}}

\newcommand{\fluxcgs}{\ensuremath{\mathrm{erg}\, \mathrm{s}^{-1}\, \mathrm{cm}^{-2}}}
\newcommand{\lumcgs}{\ensuremath{\mathrm{erg}\, \mathrm{s}^{-1}}}

\def\lapp{\ifmmode\stackrel{<}{_{\sim}}\else$\stackrel{<}{_{\sim}}$\fi}
\def\gapp{\ifmmode\stackrel{>}{_{\sim}}\else$\stackrel{>}{_{\sim}}$\fi}
\newcommand{\marka}{$^{\rm a}$}
\newcommand{\markb}{$^{\rm b}$}
\newcommand{\markc}{$^{\rm c}$}
\newcommand{\markd}{$^{\rm d}$}
\newcommand{\marke}{$^{\rm e}$}
\newcommand{\markf}{$^{\rm f}$}

\newcommand{\areacm}{\ensuremath{\mathrm{cm}^{-2}}}
\newcommand{\myflux}{\ensuremath{F_{0.5\textrm{--}8\textrm{ keV}}}}

\begin{document}
\title{A Multi-Wavelength Correlation Study of Rotation-Powered Pulsars and Their Nebulae
}

\correspondingauthor{Hongjun An}
\email{hjan@cbnu.ac.kr}

\author[0009-0001-0806-9120]{Haneul Jeong}
\email{jhnul522@gmail.com}
\affiliation{Department of Astronomy and Space Science, Chungbuk National University, Cheongju, 28644, Republic of Korea}
\author[0000-0003-0226-9524]{Chanho Kim}
\email{}
\affiliation{Department of Astronomy and Space Science, Chungbuk National University, Cheongju, 28644, Republic of Korea}
\author[0000-0002-9103-506X]{Jaegeun Park}
\email{}
\affiliation{Department of Astronomy and Space Science, Chungbuk National University, Cheongju, 28644, Republic of Korea}
\affiliation{Columbia Astrophysics Laboratory, 550 West 120th Street, New York, NY 10027, USA}
\author[0000-0002-6389-9012]{Hongjun An}
\email{}
\affiliation{Department of Astronomy and Space Science, Chungbuk National University, Cheongju, 28644, Republic of Korea}

\begin{abstract}
We present an X-ray spectral catalog of 77 rotation-powered pulsars (RPPs) and their associated pulsar wind nebulae (PWNe), and perform a multi-wavelength correlation study. We analyzed the archival X-ray data for 76 RPP systems, adopting high-precision literature measurements for the Crab pulsar and its PWN, to update previous spectral catalogs and literature measurements. The expanded datasets allowed us to improve spectral model selection and significantly reduced parameter uncertainties across the sample. The refined catalog provides a more accurate spectral characterization of these sources by applying appropriate models and adequately mitigating photon pile-up effects and background contamination. With this refined catalog, we updated empirical correlation trends between pulsar timing parameters and the multi-band emission properties of RPPs and PWNe. While our findings are broadly consistent with previous population studies, we discuss the physical implications of our updated trends for pulsar emission mechanisms and PWN modeling.
\end{abstract}


\section{Introduction}
\label{sec1}
Pulsars are neutron stars that exhibit periodic signals observed across the radio, X-ray, and gamma-ray bands. Their energy output arises primarily from rotation (spin-down), although the decay of internal magnetic fields also plays a role in a subset of the pulsar population \citep[][]{Thompson1996}. Consequently, the fundamental physical parameters of a pulsar can be characterized by its spin period ($P$) and spin-down rate ($\dot{P}$). Emission from pulsars originates from the stellar surface and/or the magnetosphere. Soft X-ray emission ($<1$\,keV) is typically thermal, produced by residual cooling, bombardment by return currents, accretion, or magnetic heating, while non-thermal emission is generated by plasma acceleration within the magnetosphere, spanning from the radio to the $> 1\,\rm{TeV}$ gamma-ray bands \citep[e.g.,][]{HESS2023}. 

This diversity in emission and power sources leads to the classification of neutron stars into several categories, including rotation-powered pulsars (RPPs), magnetars, central compact objects, isolated neutron stars, and accreting systems \citep[e.g.,][]{Kaspi2010,Harding2013}. Among these classes, RPPs are considered a primary source of energetic leptons in the Galaxy \citep[e.g.,][]{Sudoh2021}. These sources possess a sufficient potential drop to accelerate electrons and positrons (hereafter ``electrons'' refers to both species) to energies exceeding $1$\,TeV. This relativistic pulsar wind interacts with the surrounding medium to form a termination shock \citep{kennel1984}, where particles undergo further acceleration. The resulting pulsar wind nebula (PWN) is a synchrotron-emitting bubble of energetic electrons and magnetic fields, typically detected in the radio and X-ray bands. Furthermore, these PWN electrons can produce gamma rays up to PeV energies \citep[][]{Cao2024} via inverse-Compton (IC) scattering of ambient low-energy photons. Given that the RPP provides the energy source, the properties of the pulsar and its nebula are deeply coupled.

\begin{table*}[t!]
\tiny
\caption{The sample of 76 RPPs and archival X-ray observations analyzed in this work}
\label{tab1}
\begin{minipage}[t]{0.485\textwidth}
\vspace{0pt}
\centering
\begin{tabular}{|l|l|c|}
\hline
Pulsar & Obs. ID & Exp (ks) \\ \hline
J0007$+$7303 & \parbox[t]{5.93cm}{\raggedright CXO: 3835, 26662, 27102, 27103, 27104, 27105, 29118} & 194 \\
J0108$-$1431 & \parbox[t]{5.93cm}{\raggedright CXO: 7576, XMM: 0670750101} & 290 \\
J0205$+$6449 & \parbox[t]{5.93cm}{\raggedright CXO: 728, 3832, 4382, 4383, 25210, 25786, 25787, 25788, 25789, 25790, 26401, 26402, 26403, 27555, 27792, 28369} & 595 \\
J0357$+$3205 & \parbox[t]{5.93cm}{\raggedright CXO: 11239, 12008, 14207, 14208, 29834, XMM: 0674440101} & 261 \\
J0358$+$5413 & \parbox[t]{5.93cm}{\raggedright CXO: 4657, 14688, 14689, 14690, 15548, 15549, 15550, 15585, 15586} & 462 \\
J0537$-$6910 & \parbox[t]{5.93cm}{\raggedright CXO: 2783, 16192, 16193, 16195, 16196, 16197, 16201, 16202, 16203, 16442, 16444, 16445, 16446, 16615, 16617, 16621, 17561, 17562, 17602, 17642, 17660} & 1135 \\
J0540$-$6919 & \parbox[t]{5.93cm}{\raggedright CXO: 1740, 5549\markb, 7270\markb, 7271\markb} & 130 \\
J0630$-$2834 & \parbox[t]{5.93cm}{\raggedright CXO: 2010, XMM: 0206630101} & 63 \\
J0633$+$0632 & \parbox[t]{5.93cm}{\raggedright CXO: 11123, 19165, 20876, 29835} & 65 \\
J0633$+$1746 & \parbox[t]{5.93cm}{\raggedright CXO: 4674, 7592, 14691, 14692, 14693, 14694, 15551, 15552, 15595, 15622, 15623, 16318, 16319, 16372} & 678 \\
J0659$+$1414 & \parbox[t]{5.93cm}{\raggedright XMM: 0112200101, 0762890101, 0853000201, 0853000401} & 147 \\
J0826$+$2637 & \parbox[t]{5.93cm}{\raggedright XMM: 0103260601, 0784400701, 0784400801, 0784400901, 0784401001, 0784401101, 0784401201} & 174 \\
J0835$-$4510 & \parbox[t]{5.93cm}{\raggedright CXO: 2813, 2814, 2815, 2816, 2817, 2818, 2819, 2820, 10132, 10133, 10134, 10135, 10136, 10137, 10138, 10139, 12073, 12074, 12075, 24711} & 657 \\
J0855$-$4644 & \parbox[t]{5.93cm}{\raggedright CXO: 13780, 18640} & 78 \\
J0922$+$0638 & \parbox[t]{5.93cm}{\raggedright XMM: 0502920101} & 41 \\
J0946$+$0951 & \parbox[t]{5.93cm}{\raggedright XMM: 0671540201, 0671540401, 0671540501, 0671540601, 0671540701, 0743950101, 0743950201, 0743950301, 0743950401, 0743950501, 0743950601, 0743950701} & 422 \\
J0953$+$0755 & \parbox[t]{5.93cm}{\raggedright XMM: 0865380101, 0865380201, 0865380301, 0865380401} & 554 \\
J1016$-$5857 & \parbox[t]{5.93cm}{\raggedright CXO: 3855, 21357} & 112 \\
J1023$-$5746 & \parbox[t]{5.93cm}{\raggedright CXO: 3501, 6410, 6411, 12151, 20133, 20134, 21842, 21847} & 332 \\
J1048$-$5832 & \parbox[t]{5.93cm}{\raggedright CXO: 3842} & 36 \\
J1057$-$5226 & \parbox[t]{5.93cm}{\raggedright CXO: 13789, XMM: 0113050101, 0113050201, 0113050801, 0113050901, 0842820101, 0842820201} & 295 \\
J1101$-$6101 & \parbox[t]{5.93cm}{\raggedright CXO: 13787, 16007, 16517, 16518, 17421, 17422, 28352, 28519, 28520, 28521, 28522, 30572, 30573} & 528 \\
J1111$-$6039 & \parbox[t]{5.93cm}{\raggedright CXO: 2782, 14822, 14823, 14824, 16497, 16512, 16541, 16566}  & 407 \\
J1112$-$6103 & \parbox[t]{5.93cm}{\raggedright CXO: 6706, 8905} & 94 \\
J1124$-$5916 & \parbox[t]{5.93cm}{\raggedright CXO: 126, 6677, 6678, 6679, 6680, 8221, 8447, 12555, 13242, 13243, 18028, 18029, 19892, 19893, 19894, 19897, 19898, 19899, 19908} & 1128 \\
J1135$-$6055 & \parbox[t]{5.93cm}{\raggedright CXO: 3924, 15966, 17572} & 129 \\
J1136$+$1551 & \parbox[t]{5.93cm}{\raggedright XMM: 0741140201, 0741140301, 0741140401, 0741140501, 0741140601} & 140 \\
J1154$-$6250 & \parbox[t]{5.93cm}{\raggedright XMM: 0804240201} & 59 \\
J1301$-$6305 & \parbox[t]{5.93cm}{\raggedright CXO: 6098\marka, 28056\marka, 28509\marka, 28510\marka, 29079\marka, 29080\marka, 29192\marka, 29204\marka, 29205\marka, 29206\marka, XMM: 0931990101\markb} & 203 \\
J1357$-$6429 & \parbox[t]{5.93cm}{\raggedright CXO: 10880} & 60 \\
J1400$-$6325 & \parbox[t]{5.93cm}{\raggedright CXO: 9058, 12567, 17905, 19919, 19920, 21689, 26622, 27093, 27094, 27095, 27096, 27097, 27577, 27578, 27579, 27580, 27672, 27690} & 436 \\
J1418$-$6058 & \parbox[t]{5.93cm}{\raggedright CXO: 7640} & 71 \\
J1420$-$6048 & \parbox[t]{5.93cm}{\raggedright CXO: 12545} & 90 \\
J1456$-$6843 & \parbox[t]{5.93cm}{\raggedright CXO: 11822} & 35 \\
\hline
\end{tabular}
\end{minipage}\hfill
\begin{minipage}[t]{0.485\textwidth}
\vspace{0pt}
\centering
\begin{tabular}{|l|l|c|}
\hline
Pulsar & Obs. ID & Exp (ks)  \\ \hline
J1459$-$6053 & \parbox[t]{5.93cm}{\raggedright XMM: 0655020201, 0824210101} & 106 \\ 
J1509$-$5850 & \parbox[t]{5.93cm}{\raggedright CXO: 3513, 14523, 14524, 14525, 14526} & 419 \\ 
J1513$-$5908 & \parbox[t]{5.93cm}{\raggedright CXO: 754\markb, 3833\markb, 3834\markb, 4384\markb, 5534\markb, 5535\markb, 6116\markb, 6117\markb, 18023\marka, 23540\markb, 27448\markb} & 549 \\ 
J1617$-$5055 & \parbox[t]{5.93cm}{\raggedright CXO: 6684} & 57 \\
J1640$-$4631 & \parbox[t]{5.93cm}{\raggedright CXO: 7591, 12508, 16771, 17579, 17580, 17581} & 197 \\
J1709$-$4429 & \parbox[t]{5.93cm}{\raggedright CXO: 757, 4608, 20299, 20300, 20301, 20302, 20303, 20304, 21109, 21869, 21870, 21871, 21899, 22005, 22060, 22075, 22087, 22244, 22245, 22246} & 799 \\
J1718$-$3825 & \parbox[t]{5.93cm}{\raggedright CXO: 9079, 12547} & 50 \\
J1732$-$3131 & \parbox[t]{5.93cm}{\raggedright CXO: 11125} & 20 \\
J1740$+$1000 & \parbox[t]{5.93cm}{\raggedright CXO: 1989, 11250, XMM: 0803080101, 0803080201, 0803080301, 0803080401, 0803080501, 0403570101, 0403570201} & 733 \\
J1741$-$2054 & \parbox[t]{5.93cm}{\raggedright CXO: 11251, 14695, 14696, 15542, 15543, 15544, 15638} & 331 \\
J1747$-$2809 & \parbox[t]{5.93cm}{\raggedright CXO: 1036, XMM: 0112970201\markb, 0144220101\markb} & 79 \\
J1747$-$2958 & \parbox[t]{5.93cm}{\raggedright CXO: 2834, 14519, 14520, 14521, 14522, 23897} & 161 \\
J1801$-$2451 & \parbox[t]{5.93cm}{\raggedright CXO: 753} & 20 \\
J1803$-$2137 & \parbox[t]{5.93cm}{\raggedright CXO: 5590} & 30 \\
J1809$-$1917 & \parbox[t]{5.93cm}{\raggedright CXO: 3853, 14820, 16489, 20327, 20328, 20329, 20330, 20331, 20332, 20962, 20963, 20967, 21067, 21098, 21126, 21724, 21874} & 565 \\
J1809$-$2332 & \parbox[t]{5.93cm}{\raggedright CXO: 739, 12546, 29838} & 55 \\
J1811$-$1925 & \parbox[t]{5.93cm}{\raggedright CXO: 780, 781, 2322, 3909, 3910, 3911, 3912, 14830, 14831, 14832, 15652, 16323} & 480 \\
J1813$-$1246 & \parbox[t]{5.93cm}{\raggedright CXO: 14399, XMM: 0693960101} & 150 \\
J1813$-$1749 & \parbox[t]{5.93cm}{\raggedright CXO: 6685, 17440, 17695} & 60 \\
J1826$-$1256 & \parbox[t]{5.93cm}{\raggedright CXO: 2984, 3851, 7641} & 119 \\
J1826$-$1334 & \parbox[t]{5.93cm}{\raggedright CXO: 2830, XMM: 0054540501\markb, 0054540701\markb} & 82 \\
J1833$-$1034 & \parbox[t]{5.93cm}{\raggedright CXO: 1551\marka, 1552\marka, 1553\marka, 1554\marka, 3692\marka, 3693\marka, 10646\marka, 14263\marka, 14264\marka, 16420\marka, 16421\marka, 5166\markb} & 95 \\
J1836$+$5925 & \parbox[t]{5.93cm}{\raggedright CXO: 2764, XMM: 0693090101, 0693090201} & 105 \\
J1838$-$0537 & \parbox[t]{5.93cm}{\raggedright XMM: 0720750201} & 26 \\
J1838$-$0655 & \parbox[t]{5.93cm}{\raggedright CXO: 6719, 16673} & 74 \\
J1849$-$0001 & \parbox[t]{5.93cm}{\raggedright CXO: 13291, 23596, 24494, 24495} & 131 \\
J1856$+$0113 & \parbox[t]{5.93cm}{\raggedright CXO: 5548, 6312} & 92 \\
J1856$+$0245 & \parbox[t]{5.93cm}{\raggedright CXO: 12557, XMM: 0505920101} & 69 \\
J1907$+$0602 & \parbox[t]{5.93cm}{\raggedright CXO: 11124, XMM: 0605700201} & 66 \\
J1930$+$1852 & \parbox[t]{5.93cm}{\raggedright CXO: 1983, 9108, 9109, 9886, 9887} & 326 \\
J1932$+$1059 & \parbox[t]{5.93cm}{\raggedright CXO: 6657, 7230} & 46 \\
J1952$+$3252 & \parbox[t]{5.93cm}{\raggedright CXO: 1984} & 74 \\
J1957$+$5033 & \parbox[t]{5.93cm}{\raggedright CXO: 14828, XMM: 0844930101} & 100 \\
J2016$+$3711 & \parbox[t]{5.93cm}{\raggedright CXO: 1037, 11092} & 88 \\
J2021$+$3651 & \parbox[t]{5.93cm}{\raggedright CXO: 3901, 7603, 8502, 26657, 27101, 29503} & 198 \\
J2021$+$4026 & \parbox[t]{5.93cm}{\raggedright CXO: 11235, 29843, XMM: 0670590101, 0763850101} & 320 \\
J2022$+$3842 & \parbox[t]{5.93cm}{\raggedright CXO: 5586, 21313, 21314, 23048, 23049, 23173, 23174} & 255 \\
J2043$+$2740 & \parbox[t]{5.93cm}{\raggedright XMM: 0037990101 } & 17 \\
J2055$+$2539 & \parbox[t]{5.93cm}{\raggedright CXO: 16598, 16957} & 126 \\
J2225$+$6535 & \parbox[t]{5.93cm}{\raggedright CXO: 755, 6691, 7400, 13771, 14353, 14467, 23537, 24426, 24427, 24428, 24429, 24430, 24431, 24432, 24433, 24434, 24435, 24436, 24437, 24992, 26336} & 590 \\
J2229$+$6114 & \parbox[t]{5.93cm}{\raggedright CXO: 1948, 2787} & 112 \\
J2337$+$6151 & \parbox[t]{5.93cm}{\raggedright XMM: 0204070201} & 48 \\  [1.6 ex]
\hline
\end{tabular}
\end{minipage}
\vspace{-2 mm}
\begin{flushleft}
{\bf Note. Chandra datasets used in this work are available through \href{https://doi.org/10.25574/cdc.723}{Chandra Data Collection 723}}\\
\marka These data were utilized exclusively to analyze the pulsar component within the pulsar$+$PWN system.\\
\markb These data were utilized exclusively to analyze the PWN component within the pulsar$+$PWN system.
\end{flushleft}
\end{table*}

Previous population studies using X-ray and gamma-ray data have identified several key correlations that support current evolutionary models for pulsars \citep[e.g.,][]{Vigano2013} and PWNe \citep[e.g.,][]{Gelfand2009}. \citet{Becker1997} and \citet{Possenti2002} established a relationship between $\dot E_{\rm SD}$ and the X-ray luminosity of pulsars. More recent studies by \citet{Marelli2011}, \citet{Chang2023}, \citet{Xu2025}, and \citet{Aravindaraj2026} found robust correlations between their spin parameters and high-energy (X-ray and gamma-ray) emissions. Correlations between RPP properties and their associated PWNe have also been reported \citep[e.g.,][]{Li2008, Kargaltsev2013, Hsiang2021}. Conversely, the low-energy radio properties of pulsars do not appear to be significantly correlated with their high-energy or rotational properties \citep[e.g.,][]{Wu2020, Xu2025}.

Despite these findings, a comprehensive population study encompassing multiple energy bands and the RPP-PWN connection is still lacking. Previous correlation analyses relied on outdated literature measurements, which introduces inaccuracies. Instrumental effects, such as photon pile-up and background contamination, were often neglected during data analysis. Furthermore, these correlation studies occasionally introduced redundant model components that can bias the parameters used for correlation studies. These inconsistencies are particularly pronounced in the X-ray band, where individual groups typically analyze and report data independently. In contrast, gamma-ray collaborations systematically process data using uniform frameworks to publish homogeneous catalogs.

Given these issues, and considering that the volume of archival X-ray data has increased substantially, it is timely to update RPP-PWN catalogs by analyzing up-to-date observations. A refined correlation analysis is essential for firmly establishing the relationships between these properties. These results will aid in clarifying the evolution of these objects and the origin of high-energy electrons in the Galaxy.

\begin{table*}[hbt!]
\centering
\caption{Basic timing properties, distance estimates, and spectral extraction regions for the sample of 76 RPPs}
\label{tab2}
\vspace{-0.05in}
\scriptsize
\begin{tabular}{lccc|ccc|ccc|c} 
\hline\hline
Pulsar & $P$ & $\dot{P}$ & Dist. & \multicolumn{2}{c}{Pulsar regions} & Pulsar & \multicolumn{2}{c}{PWN regions} & PWN & TeV source \\
\makebox[1.4cm][l]{} & \makebox[0.6cm][c]{(s)} & \makebox[0.8cm][c]{($10^{-13}$)} & \makebox[0.8cm][c]{(kpc)} & \makebox[1.6cm][c]{source ($''$)} & \makebox[1.8cm][c]{background ($''$)} & \makebox[0.5cm][c]{Bin} & \makebox[1.6cm][c]{source ($''$)} & \makebox[1.8cm][c]{background ($''$)} & \makebox[0.5cm][c]{Bin} & \makebox[1.6cm][c]{}\\ 
\hline
J0007$+$7303	&	0.32	&	3.600	&	1.4	&		R2	&	A2--4	&	5	&	E$150\times60$	&	R60	&	20					&	VER J0006$+$727	\\
J0108$-$1431	&	0.81	&	0.001	&	0.21	&	R2, R16\marka	&	A2–4, R32\marka	&	5	&	$\cdots$	&	$\cdots$	&	$\cdots$ &	 $\cdots$\\
J0205$+$6449	&	0.07	&	1.940	&	3.2	&		A0.5--1	&	E$3\times1.5$	&	20	&	R120	&	R60	&	20					&	3C 58	\\
J0357$+$3205	&	0.44	&	0.130	&	0.835	&	R2, R16\marka	&	A2–4, R32\marka	&	20	&	$\cdots$	&	$\cdots$	&	$\cdots$	&	 $\cdots$	 \\
J0358$+$5413	&	0.16	&	0.044	&	1	&		R2	&	A2--4	&	5	&	$\cdots$	&	$\cdots$	&	$\cdots$					&	$\cdots$	\\
J0537$-$6910	&	0.02	&	0.518	&	49.7	&		R2, E$2\times3$	&	E$4\times6$	&	20	&E$10\times20$	&	R60	&	20						&	HESS J0537$-$691	\\
J0540$-$6919	&	0.05	&	4.790	&	49.7	&		B$2\times30$	&	B$2\times30$	&	20	&	R10	&	R60	&	20					&	$\cdots$	\\
J0630$-$2834	&	1.24	&	0.071	&	0.32	&	R2, R16\marka	&	A2--4, R32\marka	&	20	&	$\cdots$	&	$\cdots$	&	$\cdots$	&	$\cdots$	\\
J0633$+$0632	&	0.30	&	0.796	&	1.355	&		R2	&	A2--4	&	5	&	E$35\times45$	&	R60	&	20	&	4HWC J0634$+$0628		\\
J0633$+$1746	&	0.24	&	0.110	&	0.19	&	A1--2	&	A2--4	&	20	&	$\cdots$	&	$\cdots$	&	$\cdots$							& $\cdots$	\\
J0659$+$1414	&	0.38	&	0.549	&	0.286	&	R16\marka	&	R32\marka	&	20&	$\cdots$&	$\cdots$&	$\cdots$	& $\cdots$		\\
J0826$+$2637	&	0.53	&	0.017	&	0.5	&	R16\marka	&	R32\marka	&	20&$\cdots$&$\cdots$&$\cdots$		& $\cdots$		\\
J0835$-$4510	&	0.09	&	1.250	&	0.28	&		A0.5--2	&	A2--4	&20&	R60	&	R60	&	20							&	HESS J0835$-$455	\\
J0855$-$4644	&	0.06	&	0.073	&	5.638	&	R0.5	&	R1	&	5	&	E$50\times60$	&	R60	&	20	&	HESS J0852$-$463 \\
J0922$+$0638	&	0.43	&	0.137	&	1.1	&	R16\marka	&	R32\marka	&	5	&$\cdots$	&$\cdots$	&$\cdots$ & $\cdots$  \\
J0946$+$0951	&	1.10	&	0.035	&	0.892	&	R16\marka	&	R16\marka	&	5	&	$\cdots$	&	$\cdots$&	$\cdots$ &	$\cdots$ \\
J0953$+$0755	&	0.25	&	0.002	&	0.261	&	R16\marka	&	R32\marka	&	20	&	$\cdots$	&	$\cdots$	&	$\cdots$	&	$\cdots$\\
J1016$-$5857	&	0.11	&	0.808	&	3.162	&		R2	&	A2--5	&	5	&	R30	&	R60	&	20					&	HESS J1018$-$589B	\\
J1023$-$5746	&	0.11	&	3.840	&	2.08	&	R2, E$5\times7$	&	A2--4, A7.5--10	&	5	&$\cdots$	&$\cdots$&$\cdots$	& HESS J1023$-$575 	\\
J1048$-$5832	&	0.12	&	0.961	&	2.9	&		R2	&	A2--4	&	5	&	E$11\times15$	&	R60	&	20					&	$\cdots$	\\
J1057$-$5226	&	0.20	&	0.058	&	0.093	&	R2, R16\marka	&	A2--4, R32\marka	&	5	&	$\cdots$&	$\cdots$&	$\cdots$& $\cdots$ 	\\
J1101$-$6101	&	0.06	&	0.086	&	7	&		R2	&	A2--4	&20	&	$\cdots$	&$\cdots$&$\cdots$									&	$\cdots$	\\
J1111$-$6039	&	0.11	&	1.960	&	5	&	R2	&	A2--4	&	30	&	E$180\times120$	&	$2\times$R60	&	30							&	$\cdots$\\
J1112$-$6103	&	0.06	&	0.315	&	4.464	&	R2	&	A2--4	&	5	&	R30	&	R30	&	30&	$\cdots$ \\
J1124$-$5916	&	0.14	&	7.530	&	5	&		R2	&	A2--4	&5&	R50	&	$2\times\rm	R30$	&	20 &	$\cdots$	\\
J1135$-$6055	&	0.11	&	0.793	&	2.9	&	R2	&	A2--4	&1&	$\cdots$	&	$\cdots$	&	$\cdots$	&	$\cdots$ \\
J1136$+$1551	&	1.19	&	0.037	&	0.37	&	R16\marka	&	R32\marka	&5	&$\cdots$	&	$\cdots$	&	$\cdots$	& $\cdots$ 	\\
J1154$-$6250	&	0.28	&	0.006	&	1.358	&	R16\marka	&	R32\marka	&	1&$\cdots$	&	$\cdots$	&	$\cdots$& $\cdots$ 	\\
J1301$-$6305	&	0.18	&	2.670	&	10.717	&		R2	&	A2--4	&5&	E$80\times60$\marka	&	$2\times	\rm	R	60$	&	20				&	HESS J1303$-$631	\\
J1357$-$6429	&	0.17	&	3.600	&	3.1	&		R1	&	A1--3	&5&	E$10\times5$	&	$2\times	\rm	R5$	&	20					&	HESS J1356$-$645	\\
J1400$-$6325	&	0.03	&	0.389	&	7	&		A0.5$-$2	&	A2--4	&	20	&	R55	&	A80--100	&	20					&	$\cdots$	\\
J1418$-$6058	&	0.11	&	1.690	&	1.885	&		R2	&	A2--4	&5&	R180	&	$2\times	\rm	R	90$	&20					&	HESS J1418$-$609	\\
J1420$-$6048	&	0.07	&	0.832	&	5.632	&		R2	&	A2--4	&5&	R150	&	$2\times	\rm	R	70$	&	20				&	HESS J1420$-$607	\\
J1456$-$6843	&	0.26	&	0.001	&	0.43	&	R2	&	A2--4	&	5	&	$\cdots$	&	$\cdots$	&	$\cdots$& $\cdots$ \\
J1459$-$6053	&	0.10	&	0.253	&	1.84	&	R16\marka	&	R32\marka	&	5	&$\cdots$	&	$\cdots$	&	$\cdots$&	HESS J1458$-$608 \\
J1509$-$5850	&	0.09	&	0.092	&	3.371	&		R2	&	A2--4	&5&	$\cdots$	&	$\cdots$	&	$\cdots$							&	$\cdots$	\\
J1513$-$5908	&	0.15	&	15.300	&	4.4	&		B$4\times20$	&	B$4\times20$	&5	&	E$360\times240$	&	$\rm	R420$\markb	&	20				&	HESS J1514$-$591	\\
J1617$-$5055	&	0.07	&	1.350	&	4.743	&		R1	&	A1--3	&50	&	R50	&	$2\times	\rm	R	40$	&	20			&	HESS J1616$-$508	\\
J1640$-$4631	&	0.21	&	9.760	&	12.75	&		R2	&	A2--4	&	5	&	R40	&	R80	&	20					&	HESS J1640$-$465	\\
J1709$-$4429	&	0.10	&	0.930	&	2.6	&		R2	&	A2--4	&5&	E$40\times30$	&	$2\times	\rm	R	30$	&	20				&	HESS J1708$-$443	\\
J1718$-$3825	&	0.07	&	0.132	&	3.488	&		R2	&	A2--4&	5	&	E$20\times15$	&	$2\times	\rm	R15$	&	20				&	HESS J1718$-$385	\\
J1732$-$3131	&	0.20	&	0.280	&	0.641	&	R2	&	A2--4	&	5	&	$\cdots$	&	$\cdots$	&	$\cdots$	&	$\cdots$  \\
J1740$+$1000	&	0.15	&	0.213	&	1.227	&		R2, R16\marka	&	A2--4, $2\times \rm R16$\marka	&	5, 30&	$\cdots$	&	$\cdots$	&	$\cdots$	&	 4HWC J1740+0950	\\
J1741$-$2054	&	0.41	&	0.170	&	0.3	&	R2	&	A2--4	&	30	&	$\cdots$	&	$\cdots$	&	$\cdots$	& $\cdots$ 	\\
J1747$-$2809	&	0.05	&	1.560	&	8.141	&		R1	&	A1--3	&	1	&	R70	&	$2\times	\rm	R50$	&	20			&	HESS J1747$-$281	\\
J1747$-$2958	&	0.10	&	0.613	&	2.52	&		R1	&	A1--3	&	5	&	$\cdots$	&	$\cdots$	&	$\cdots$&	$\cdots$\\
J1801$-$2451	&	0.12	&	1.280	&	3.803	&			R2	&	A2--4	&	5	&$\cdots$ &	$\cdots$ &	$\cdots$&	$\cdots$\\
J1803$-$2137	&	0.13	&	1.340	&	4.4	&		R2	&	A2--4	&	1	&	E$7\times6$	&	$2\times	\rm	R5$	&	1			&	HESS J1804$-$216	\\
J1809$-$1917	&	0.08	&	0.255	&	3.268	&		R1	&	A1--3	&	1	&	E$16\times10$	&	$2\times	\rm	R10$	&	20			&	HESS J1809$-$193\markc	\\
J1809$-$2332	&	0.15	&	0.344	&	0.88	&		R2	&	A2--4	&	5	&	$\cdots$	&	$\cdots$	&	$\cdots$					&	$\cdots$	\\
J1811$-$1925	&	0.06	&	0.440	&	5	&		A1--2&	A2--4&	5&	E$25\times45$	& $4\times \rm R15$	&	20									&	HESS J1809$-$193\markc	\\
J1813$-$1246	&	0.05	&	0.176	&	2.635	&	R2, R16\marka	&	A2--4, R16\marka	&	20	&$\cdots$	&	$\cdots$	&	$\cdots$ &	HESS J1813$-$126 \\
J1813$-$1749	&	0.04	&	1.270	&	6.147	&		R2, E$2\times4$	&	A2--4, E$4\times8$	&	5	&	R100	&	R90	&	20			&	HESS J1813$-$178	\\
J1826$-$1256	&	0.11	&	1.210	&	1.55	&		R2	&	A2--4&	5&	R45	&	R45	&	20							&	HESS J1826$-$130	\\
J1826$-$1334	&	0.10	&	0.753	&	3.606	&		R0.5	&	A1--2	&	5	&	A30--200\marka	&	R60$+2\times	\rm	R	100$	& 30	&	HESS J1825$-$137	\\
J1833$-$1034	&	0.06	&	2.020	&	4.1	&		R2	&	A2--4	&	5	&	R40	&	R30$+$R40	&	20				&	HESS J1833$-$105	\\
J1836$+$5925	&	0.17	&	0.015	&	0.3	&	R2, R16\marka	&	A2--10, R32\marka	&	20	&	$\cdots$	&	$\cdots$	&	$\cdots$	&	$\cdots$ \\
J1838$-$0537	&	0.15	&	4.510	&	1.3	&	R2	&	A2--4	&	5	&	$\cdots$	&	$\cdots$	&	$\cdots$		&	HESS J1841$-$055 \\
J1838$-$0655	&	0.07	&	0.492	&	6.6	&		E5--7, E6--9	&	R10	&	5	&	R90	&	R60	&	20				&	HESS J1837$-$069	\\
J1849$-$0001	&	0.04	&	0.142	&	7	&		A1--2	&	A2--4&	5	&	A5--120	&	R120 &20								&	HESS J1849$-$000 \\
\multicolumn{11}{c}{{Continued on next page}} \\
\hline
\end{tabular}
\end{table*}
\begin{table*}[hbt!]
\centering
\scriptsize
\begin{tabular}{lccc|ccc|ccc|c}
\hline \hline
Pulsar & $P$ & $\dot{P}$ & Dist. & \multicolumn{2}{c}{Pulsar regions} & Pulsar & \multicolumn{2}{c}{PWN regions} & PWN & TeV source \\
\makebox[1.4cm][l]{} & \makebox[0.6cm][c]{(s)} & \makebox[0.8cm][c]{($10^{-13}$)} & \makebox[0.8cm][c]{(kpc)} & \makebox[1.6cm][c]{source ($''$)} & \makebox[1.8cm][c]{background ($''$)} & \makebox[0.5cm][c]{Bin} & \makebox[1.6cm][c]{source ($''$)} & \makebox[1.8cm][c]{background ($''$)} & \makebox[0.5cm][c]{Bin} & \makebox[1.6cm][c]{}\\ 
\hline
J1856$+$0113	&	0.27	&	2.080	&	3.3	&		R2	&	A2--4&5	&	$\cdots$	&	$\cdots$	&	$\cdots$							& $\cdots$	\\
J1856$+$0245	&	0.08	&	0.621	&	6.318	&	R2	&	A2--4&	5	&	$\cdots$	&	$\cdots$	&	$\cdots$	 &	HESS J1857$+$026 \\
J1907$+$0602	&	0.11	&	0.868	&	2.37	&	R2, R16\marka	&	A2--4, R32\marka	&	5	&$\cdots$	&	$\cdots$	&	$\cdots$ &	HESS J1908$+$063 \\
J1930$+$1852	&	0.14	&	7.510	&	7	&		R2	&	A2--4	&	20&	E$40\times60$	&	R50	&	20						&	HESS J1930$+$188	\\
J1932$+$1059	&	0.23	&	0.012	&	0.31	&		R2	&	A2--4	&20	&	$\cdots$	&	$\cdots$	&	$\cdots$						&	$\cdots$	\\
J1952$+$3252	&	0.04	&	0.058	&	3	&		A1--2&	A2--4	&	20	&$\cdots$	&	$\cdots$	&	$\cdots$							&	$\cdots$	\\
J1957$+$5033	&	0.37	&	0.071	&	1.365	&	R2, R10\marka&	A2--4, R16\marka&	5	&	$\cdots$	&	$\cdots$	&	$\cdots$	&	$\cdots$\\
J2016$+$3711	&	0.05	&	0.725	&	13.298	&			R2	&	A2--4	&	5	&	E$120\times150$	&	R20$+$R40$+$R60	&	30		&	VER J2016$+$371	\\
J2021$+$3651	&	0.10	&	0.957	&	1.8	&		R2	&	A2--4	&	20	&	R40	&	R40	&	30					&	4HWC J2022+3715	\\
J2021$+$4026	&	0.27	&	0.547	&	2.15	&	R2, R16\marka	&	A2--4, R16\marka	&	20&$\cdots$	&$\cdots$&	$\cdots$	& $\cdots$ 	\\
J2022$+$3842	&	0.05	&	0.861	&	10	&		R2&	A2--4	&	20	&	E$5\times12$	&	R12	&	20						&	$\cdots$\\
J2043$+$2740	&	0.10	&	0.013	&	1.48	&	R16\marka	&	R32\marka	&	5	&$\cdots$&$\cdots$	&	$\cdots$	&	$\cdots$  \\
J2055$+$2539	&	0.32	&	0.041	&	0.62	&	R2	&	A2--4	&	5	&$\cdots$&$\cdots$	&	$\cdots$		& $\cdots$ 	\\
J2225$+$6535	&	0.68	&	0.097	&	0.9	&		R2	&	A2--4	&	5	&$\cdots$	&	$\cdots$	&	$\cdots$						&	$\cdots$	\\
J2229$+$6114	&	0.05	&	0.774	&	3	&		R2	&	A2--4	&	5	&	R70	&	R70	&	20					&	4HWC J2228+6058	\\
J2337$+$6151	&	0.50	&	1.930	&	0.7	&	R16\marka	&	R32\marka	&	5	&$\cdots$	&	$\cdots$	&	$\cdots$ &	$\cdots$\\
\hline
\end{tabular}
\vspace{-2mm}
\begin{flushleft}
\scriptsize
{\bf Note.} Basic pulsar parameters and the shape of extraction regions. R: circle, A: annulus, E: ellipse, and B: box. The ``Bin'' column shows the minimum number of counts per spectral bin.\\
\marka Regions for XMM-Newton data analysis.\\
\markb This large region encompasses the PWN of PSR~J1513$-$5908 and the thermal shell RCW~89 which were excised.\\
\markc This TeV source is associated with two X-ray PWNe.
\end{flushleft}
\end{table*}

In this paper, we present an analysis of X-ray data for 76 RPPs and their PWNe (and literature measurements for the Crab pulsar and nebula), constructing an updated catalog of their emission properties. We then combine this X-ray catalog with published gamma-ray catalogs and perform a correlation study of RPPs and their associated PWNe to integrate their X-ray, GeV, and TeV emission properties with the rotational parameters of the pulsars. The structure of this paper is as follows; we describe the sample selection process in Section~\ref{sec2} and present our X-ray data analysis results in Section~\ref{sec3}. We perform correlation analyses in Section~\ref{sec4}, followed by a discussion of their physical implications in Section~\ref{sec5}. We present a summary and our conclusions in Section~\ref{sec6}.

\section{Sample Selection and Data Collection}
\label{sec2}
We selected a sample of 77 young, energetic RPPs that exhibit detectable X-ray emission (76 in Table~\ref{tab1} and the Crab pulsar PSR~J0534$+$2200). This sample is primarily based on previous catalogs \citep[e.g.,][hereafter C23]{Chang2023}, supplemented with recently identified RPPs. Rotational parameters and distance estimates were obtained from the ATNF pulsar catalog \citep{ATNF2005}. For pulsars lacking catalog distances (PSR~J1838$-$0537, PSR~J1111$-$6039, PSR~J1135$-$6055, and PSR~J1849$-$0001), we adopted values from the literature \citep[][respectively]{Chang2023, Slane2012, Bordas2020, Gagnon2024}. Gamma-ray properties of the pulsars were taken from the third Fermi-LAT pulsar catalog \citep[3PC;][]{Smith2023}.\footnote{\url{https://fermi.gsfc.nasa.gov/ssc/data/access/lat/3rd_PSR_catalog/}} To determine the X-ray spectral properties of the sources, we conducted analyses of archival Chandra and XMM-Newton observations (Section~\ref{sec3}).

Within our RPP sample, 38 sources possess TeV PWNe. The properties of the TeV PWNe were compiled from the H.E.S.S. Galactic plane survey \citep[30 PWNe;][]{Hesscollabo2018},\footnote{https://www.mpi-hd.mpg.de/HESS/hgps/} the 4HWC catalog \citep[5 PWNe: PSR~J0534$+$2200, PSR~J0633$+$1746, PSR~J1740$+$1000, PSR~J2021$+$3651, and PSR~J2229$+$6114;][]{Alfaro2026}, and literature \citep[PSR~J0007$+$7303, PSR~J0205$+$6449, and PSR~J2016$+$3711;][]{Aliu2013,Aliu2014,Aleksi2014}. 

For X-ray PWNe, we restricted our analysis to the main nebula, the bright part of each PWN. We excluded faint, highly extended emission because it represents an aged population of electrons that have escaped the main nebula; this component may not directly trace the pulsar's current spin-down properties. Similarly, we excluded mature bow-shock PWNe; their morphologies and emission properties are strongly influenced by the interaction between the pulsar's proper motion and the local interstellar medium, and thus may not directly reflect the current spin-down properties of the host pulsar. 

However, we note that TeV emission from PWNe can arise from cooled population of electrons, reflecting the cooling history. Consequently, omitting the faint X-ray emission region would weaken the correlations between X-ray and TeV emission properties of PWNe. Likewise, correlations between pulsars' present-day spin parameters and TeV emission properties would also be blurred.

Because the boundary of the bright PWN region is not formally defined and the observed morphologies of the sources vary widely due to diverse effects such as distinct environments, energy-dependent emission, or contamination by other components (e.g., supernova remnant shells), it was challenging to apply a uniform criterion for the region selection. Consequently, we determined these boundaries via visual inspection, which could result in inaccuracies in our correlation study involving PWN properties. Additionally, different levels of interstellar absorption also affect our selection, potentially introducing a bias into the X-ray PWN sample. Furthermore, while PWNe often exhibit spatially varying X-ray properties \citep[e.g.,][]{Kargaltsev2017}, we measured spatially averaged properties. Incorporating spatial variations into correlation studies would require dedicated, source-specific data analyses for each individual PWN, followed by parametrization of physical quantities via multi-zone SED modeling \citep[e.g.,][]{Park2023b}, both of which are beyond the scope of this paper. Consequently, correlations involving the X-ray PWN properties should be interpreted with caution.

\section{X-ray Data Analysis and Comparison with Previous Results}
\label{sec3}
Given the high angular resolution required to decouple the pulsar from its nebula, we prioritized Chandra data, supplementing them with XMM-Newton observations where appropriate. Our analysis utilized Chandra timed-exposure (TE) and/or XMM-Newton imaging mode data. For sources severely affected by pile-up in TE mode, we excised the central core or analyzed Chandra continuous-clock (CC) data to mitigate the pile-up effects. For highly observed calibration targets (e.g., the Crab nebula and G21.5$-$0.9), we either adopted high-precision literature results or analyzed a selected subset of high-quality observations to verify previous measurements. The observations analyzed for each source are listed in Table~\ref{tab1}.

\subsection{Data Reduction and Analysis}
\label{sec3_1}
Data reduction was performed using standard pipelines: \texttt{chandra\_repro} within CIAO~4.18 for Chandra, and \texttt{emproc}/\texttt{epproc} within SAS~22.1.0 for XMM-Newton. The XMM-Newton data were further filtered to remove soft-proton flares via standard background-flare screening. For the default pulsar spectral extractions, we used circular regions centered on the source with radii of $R=2''$ for Chandra and $R=16''$ for XMM-Newton. Corresponding backgrounds were extracted from an $R=2''\textrm{--}4''$ annulus centered on the pulsar for Chandra, and an $R=32''$ circular source-free region on the same detector chip for XMM-Newton.

\begin{table*}[hbt!]
\centering
\caption{X-ray spectral analysis results for the sample of 77 RPPs and their associated PWNe}
\label{tab3}
\vspace{-0.05in}
\scriptsize
\begin{tabular}{lcccccccc} 
\hline\hline
\makebox[1.8cm][l]{Pulsar} & \makebox[1.6cm][c]{$N_{\rm H}$} & \makebox[1.6cm][c]{$\Gamma_{\textrm{PSR}}$} & \makebox[1.6cm][c]{$\myflux$\marka} & \makebox[1.6cm][c]{$kT$} & \makebox[1.6cm][c]{$L_{\text{BB}}$\marka} & \makebox[1.6cm][c]{$\Gamma_{\textrm{PWN}}$} & \makebox[1.6cm][c]{$\myflux$} & \makebox[1cm][c]{Ref.\markb} \\
 & ($10^{22}$\,\areacm) &  &  & (keV) &  & & & \\  \hline
J0007$+$7303  & $0.14 \pm 0.04$  & $1.47 \pm 0.12$  & $0.61 \pm 0.05$ & $\cdots$ & $\cdots$ & $1.72 \pm 0.16$ & $4.07 \pm 0.28$ & 1 \\ 
J0108$-$1431  & $0.07 \pm 0.04$  & $3.47 \pm 0.35$ & $0.09 ^{+0.02}_{-0.01}$ & $\cdots$ & $\cdots$ & $\cdots$ & $\cdots$ &  2  \\ 
J0205$+$6449  & $0.52 \pm 0.01$ & $1.81 \pm 0.03$ & $10.3 ^{+0.17}_{-0.15}$ & $0.15 \pm 0.007$ & $19.1^{+9.9}_{-15.6}$ & $2.22 \pm 0.01$ & $154.10 \pm1.03$  & 3, 4 \\ 
J0357$+$3205  & $0.12 \pm 0.03$  & $2.18 \pm 0.09$ & $0.45 \pm 0.03$ & $0.085 \pm 0.007$ & $0.72\substack{+0.44\\-0.27}$ & $\cdots$ & $\cdots$  & 5 \\ 
J0358$+$5413  & $0.71 \pm 0.09$  & $1.29 \pm 0.26$ & $0.54 \pm 0.08$ & $0.17 \pm 0.04$& $0.34\substack{+0.33\\-0.15}$ &  $\cdots$ & $\cdots$  & 6 \\ 
J0534$+$2200\markc  & $0.32 \pm 0.01$ & $1.547 \pm 0.023$ & $29508 \pm 528$  &$\cdots$ & $\cdots$& $2.108 \pm 0.006$ & $37758 \pm106$  & 7, 8 \\ 
J0537$-$6910  & $0.78 \pm 0.02$  & $1.83 \pm 0.02$ & $25.85 \substack{+0.82\\ -0.81}$ &$\cdots$ &$\cdots$ & $2.63 \pm 0.01$ & $53.98 \pm0.97$  & 9,10 \\ 
J0540$-$6919  & $0.69 \pm 0.02$  & $1.87 \pm 0.03$ & $216.57 \substack{+2.95\\ -2.91}$ &$\cdots$ & $\cdots$& $2.22 \pm 0.07$ & $11.85 \substack{+0.56\\ -0.53}$  & 11, 12 \\ 
J0630$-$2834  & $0.11 \pm 0.03$  & $2.95 \pm 0.23$ & $0.43 \pm 0.05$ & $\cdots$& $\cdots$&$\cdots$ &$\cdots$ &  13 \\ 
J0633$+$0632  & $0.91 \pm 0.81$  & $1.85 \pm 0.45$ & $0.46 \substack{+0.07\\ -0.06}$ & $0.12 \pm 0.02$  & $3.27\substack{+2.47\\-1.19}$ & $1.30 \pm 0.16$ & $1.66 \substack{+0.20\\ -0.17}$  & 14, 15 \\ 
J0633$+$1746  & $0.07 \pm 0.08$ & $ 1.53\pm 0.01$ & $2.72 \substack{+0.26\\ -0.24}$  & $0.061 \pm 0.005$ & $0.61\substack{+0.72\\-0.34}$ &$\cdots$ & $\cdots$ & 16 \\ 
              &                 &                 &                                 & $0.38  \pm 0.03$\markd  & $0.027\substack{+0.006\\-0.005}$\markd & & &  \\ 
J0659$+$1414  & $0.04 \pm 0.01$ & $1.60 \pm 0.09$ & $1.58 \pm 0.06$ & $0.065 \pm 0.002$ & $42.13\substack{+6.25\\-3.55}$ & $\cdots$ & $\cdots$ & 17 \\ 
              &                 &                 &                 & $0.126 \pm 0.003$\markd & $2.61\substack{+0.29\\-0.28}$\markd & & &  \\ 
J0826$+$2637  & $0.05 \pm 0.03$  & $2.49 \pm 0.17$ & $0.14 \substack{+0.04\\ -0.03}$  & $\cdots$& $\cdots$& $\cdots$&$\cdots$  & 18 \\ 
J0835$-$4510  & $0.023 \pm 0.002$ & $2.10 \pm 0.02$ & $20.35 \substack{+1.05\\ -1.03}$ & $0.130 \pm 0.002$ & $6.54 \substack{+0.07\\-0.05}$ & $1.600 \pm 0.005$\marke & $543.25 \pm 1.68$  & 19,20 \\ 
J0855$-$4644  & $0.45\pm0.08$   & $1.64 \pm 0.41$ & $0.16\pm0.03$ &$\cdots$ & $\cdots$& $1.65 \pm 0.02$ & $8.78 \pm 0.34$  & 21,22 \\ 
J0922$+$0638  & $0.02 \pm 0.08$   & $2.55 \pm 0.62$ & $0.13 \pm 0.03$ & $\cdots$& $\cdots$& $\cdots$& $\cdots$ & 23 \\ 
J0946$+$0951 (B)\markf & $0.05 \pm 0.07$ & $2.22 \pm 0.48$ & $0.06 \substack{+0.08\\ -0.03}$ & $0.22 \pm 0.03$ & $0.054 \substack{+0.024\\ -0.018}$ & $\cdots$ & $\cdots$ & 24 \\ 
J0946$+$0951 (Q)\markf & $0.05 \pm 0.07$ & $2.87 \pm 0.61$ & $0.12 \substack{+0.12\\ -0.06}$ & $0.26 \pm 0.03$ & $0.039 \substack{+0.015\\ -0.014}$ & $\cdots$ & $\cdots$ & 24 \\ 
J0953$+$0755  & $0.06 \pm 0.01$ & $2.07 \pm 0.03$ & $0.69 \pm 0.03$ & $\cdots$& $\cdots$& $\cdots$& $\cdots$  & 25 \\ 
J1016$-$5857  & $1.30 \pm 0.22$  & $1.62 \pm 0.16$ & $1.25 \substack{+0.16\\ -0.14}$ & $\cdots$&$\cdots$ & $1.92 \pm 0.17$ & $10.79 \substack{+1.26\\ -1.13}$  & 26 \\ 
J1023$-$5746  & $1.82 \pm 0.53$  & $1.26 \pm 0.25$ & $1.00 \substack{+0.15\\ -0.13}$ & $\cdots$& $\cdots$& $\cdots$&$\cdots$ & 27 \\ 
J1048$-$5832  & $0.93 \pm 0.49$  & $1.55 \pm 0.52$ & $0.31 \pm 0.07$ & $\cdots$& $\cdots$& $1.36 \pm 0.48$ & $0.63 \substack{+0.09\\ -0.07}$  & 28 \\ 
J1057$-$5226  & $0.020 \pm 0.003$ & $1.81 \pm 0.10$ & $0.82 \pm 0.04$ & $0.071 \pm 0.001$ & $0.515 \substack{+0.032\\ -0.030}$ & $\cdots$&$\cdots$  & 29 \\ 
              &                   &                 &                 & $0.160 \pm 0.006$\markd & $0.022 \pm0.002$\markd & &  &  \\ 
J1101$-$6101  & $1.19 \pm 0.07$ & $1.03 \pm 0.04$ & $5.91 \pm 0.13$ & $\cdots$& $\cdots$& $\cdots$& $\cdots$ & 30 \\
J1111$-$6039  & $1.00\pm0.04$ & $1.21\pm0.04$ & $2.64 \pm 0.13$ & $\cdots$ & $\cdots$ & $1.85\pm0.03$ & $38.65\substack{+1.01\\-0.99}$  & 31 \\ 
J1112$-$6103  & $2.45\pm0.52$ & $1.75\pm0.30$ & $0.82 \substack{+0.18\\-0.15}$ & $\cdots$ & $\cdots$ & $2.01\pm0.34$ & $1.69\substack{+0.49\\-0.38}$  & 32 \\ 
J1124$-$5916 & $0.40\pm0.03$ & $1.50\pm0.07$ &  $6.81\substack{+0.33\\-0.31}$ & $0.443\pm0.016$ & $35.00\pm6.25$ & $1.95\pm0.02$ & $97.5\substack{+1.45\\-1.43}$  & 33 \\ 
J1135$-$6055 & $0.47\pm0.26$ & $1.18\pm0.29$ & $0.25\substack{+0.04\\-0.03}$ & $\cdots$ & $\cdots$ & $\cdots$ & $\cdots$  &  34 \\ 
J1136$+$1551 & $0.046\pm0.041$ & $2.87\pm0.34$ & $0.046\pm0.001$ & $\cdots$ & $\cdots$ & $\cdots$ & $\cdots$  &  35 \\ 
J1154$-$6250 & $0.12\pm0.18$ & $\cdots$ & $\cdots$ & $0.29\pm0.06$ & $0.07\substack{+0.05\\-0.03}$ & $\cdots$ & $\cdots$  &  36 \\ 
J1301$-$6305 & $2.10\pm0.59$ & $1.09\pm0.24$ & $0.55\substack{+0.09\\-0.07}$ & $\cdots$ & $\cdots$ & $1.55\pm0.40$ & $1.57\substack{+0.42\\-0.33}$  &  37 \\ 
J1357$-$6429 & $0.63\pm0.20$ & $1.69\pm0.32$ & $0.57\substack{+0.10\\-0.08}$ & $0.14\pm0.02$ &$29.60\substack{+39.21\\-14.70}$& $1.60\pm0.22$ & $ 0.80\substack{+0.09\\-0.08}$  &  38 \\ 
J1400$-$6325 & $3.54\pm0.02$ & $1.64\pm0.04$ & $40.29\substack{+1.73\\-1.66}$ & $\cdots$ & $\cdots$ & $2.05\pm0.01$ & $275.75\substack{+2.62\\-2.60}$  & 39, 40 \\ 
J1418$-$6058 & $3.61\pm0.27$ & $1.26\pm0.21$ & $1.14\substack{+0.11\\-0.10}$ & $\cdots$ & $\cdots$ & $1.75\pm0.11$ & $50.48\substack{+3.81\\-3.54}$  &  41, 42 \\ 
J1420$-$6048 & $5.81\pm0.73$ & $0.54\pm0.24$ &  $1.13\pm0.10$ & $\cdots$ & $\cdots$ & $1.67\pm0.21$ & $26.19\substack{+3.93\\-3.41}$  & 43  \\ 
J1456$-$6843 & 0.026 (fixed) & $1.51\pm0.56$ & $0.16\substack{+0.08\\-0.05}$ & $0.35\pm0.04$ & $0.04\substack{+0.02\\-0.01}$& $\cdots$ & $\cdots$  &  44 \\ 
J1459$-$6053 & $0.58\pm0.16$ & $1.52\pm0.18$ & $0.375\substack{+0.070\\-0.059}$ & $\cdots$ & $\cdots$ & $\cdots$ & $\cdots$  & 45 \\ 
J1509$-$5850 & $1.27\pm0.30$ & $1.32\pm0.17$ & $0.42\pm0.05$& $\cdots$ & $\cdots$ & $\cdots$ & $\cdots$  & 46 \\ 
J1513$-$5908 & $1.46\pm0.02$ & $1.22\pm0.01$ & $269.03\substack{+1.56\\-1.55}$ & $\cdots$ & $\cdots$ & $1.922\pm0.006$ & $1258.9\pm8.6$  & 47, 48 \\ 
J1617$-$5055 &$4.76\pm0.27$ & $1.13\pm0.08$ & $38.43\substack{+1.40\\-1.35}$ & $\cdots$ & $\cdots$ & $1.43\pm0.15$ & $7.38\substack{+0.54\\-0.50}$   &  49 \\ 
J1640$-$4631 & $14.60\pm1.93$ & $0.65\pm0.25$ & $2.82\substack{+0.40\\-0.35}$ & $\cdots$ & $\cdots$ & $1.84\pm0.31$ & $11.20\substack{+3.47\\-2.64}$  &  50 \\ 
J1709$-$4429 & $0.63\pm0.02$ & $1.43\pm0.06$ & $2.13\pm0.07$ & $0.181\pm0.004$ & $43.87\substack{+3.65\\-3.24}$& $1.45\pm0.02$ & $9.29\pm0.15$  &  51 \\ 
J1718$-$3825 & $0.36\pm0.11$ & $1.39\pm0.16$ & $0.92\pm0.08$ & $\cdots$ & $\cdots$ & $1.00\pm0.16$ & $1.22\substack{+0.12\\-0.11}$ &  52, 53 \\ 
J1732$-$3131 & $0.35\pm0.32$ & $2.66\pm0.79$ & $0.32\substack{+0.16\\-0.11}$ & $\cdots$ & $\cdots$ & $\cdots$ & $\cdots$  & 54 \\ 
J1740$+$1000 & $0.12\pm0.01$ & $1.92\pm0.13$& $ 0.266^{+0.017}_{-0.016}$  & $0.059\pm0.002 $ & $2.81\substack{+0.42\\-0.36}$ & $\cdots$ & $\cdots$  &  55 \\ 
&   &   &  & $0.131 \pm 0.004$\markd & $24.91\substack{+7.35\\-5.40}$\markd & & &  \\ 
J1741$-$2054 & $0.11\pm0.02$ & $2.61\pm0.09$ & $2.88\substack{+0.21\\-0.20}$ & $0.067 \pm 0.003$ & $1.67\substack{+0.57\\-0.41}$\markd  & $\cdots$ & $\cdots$  & 56 \\ 
& & & & $0.42\pm0.04$\markd & $0.06\pm0.01$ &  & &  \\ 
J1747$-$2809 & $18.57\pm0.62$ & $0.25\pm0.73$ & $1.76\substack{+0.37\\-0.31}$ & $\cdots$ & $\cdots$ & $1.96\pm0.07$ & $107.02\substack{+8.87\\-8.19}$  & 57  \\ 
J1747$-$2958 & $3.90\pm0.08$& $1.37\pm0.05$ & $18.87\pm0.07$ & $\cdots$ & $\cdots$ & $\cdots$ & $\cdots$  &  58 \\ 
J1801$-$2451 & $4.76\pm0.70$ & $1.38\pm0.27$ & $7.69\substack{+1.14\\-0.99}$ & $\cdots$ & $\cdots$ & $\cdots$ & $\cdots$  &  59 \\ 
J1803$-$2137 & $0.60\pm0.50$ & $1.49\pm0.47$ & $0.35\substack{+0.08\\-0.07}$ & $\cdots$ & $\cdots$ & $0.95\pm0.43$ & $0.38\substack{+0.08\\-0.07}$  & 60  \\ 
J1809$-$1917 & $0.93\pm0.10$  & $1.26\pm0.19$ & $0.33\pm0.04$ & $0.17\pm0.02$ & $6.67\substack{+5.41\\-2.53}$ & $1.43\pm0.07$ & $1.66\pm0.10$  & 61  \\ 
J1809$-$2332 & $1.00\pm0.25$ & $1.59\pm0.63$ & $1.23 \substack{+0.30\\ -0.24}$ & $0.19 \pm 0.04$ & $10.41 \substack{+4.31\\-6.63}$ & $\cdots$ & $\cdots$  &  62 \\ 
J1811$-$1925 & $2.44\pm0.26$ & $1.05\pm0.10$ &$28.9^{+3.5}_{-3.4}$& $\cdots$& $\cdots$& $1.84\pm0.09$& $48.4^{+4.2}_{-3.9}$  &  63 \\ 
J1813$-$1246 & $3.32\pm0.20$ & $1.11\pm0.05$ & $9.03\pm0.29$ & $0.10\pm0.01 $& $1111^{+2173}_{-701}$&$\cdots$ & $\cdots$  & 64 \\ 
\multicolumn{9}{c}{{Continued on next page}} \\
\hline
\end{tabular}
\end{table*}
\begin{table*}[hbt!]
\centering
\scriptsize
\begin{tabular}{lcccccccc}
\hline \hline
\makebox[1.8cm][l]{Pulsar} & \makebox[1.6cm][c]{$N_{\rm H}$} & \makebox[1.6cm][c]{$\Gamma_{\textrm{PSR}}$} & \makebox[1.6cm][c]{$\myflux$\marka} & \makebox[1.6cm][c]{$kT$} & \makebox[1.6cm][c]{$L_{\text{BB}}$\marka} & \makebox[1.6cm][c]{$\Gamma_{\textrm{PWN}}$} & \makebox[1.6cm][c]{$\myflux$} & \makebox[1cm][c]{Ref.\markb} \\
 & ($10^{22}$\,\areacm) &  &  & (keV) &  & & & \\  \hline
J1813$-$1749 & $13.5\pm0.6$ & $1.29\pm0.13$ & $22.6\substack{+1.9\\-1.7}$ & $\cdots$& $\cdots$ & $1.66\pm0.10$&$184\substack{+16\\-15}$  &  65 \\ 
J1826$-$1256& $3.07\pm0.57$ & $1.19\pm0.25$ & $0.95\substack{+0.16\\-0.14}$ & $\cdots$& $\cdots$& $1.70\pm0.26$ & $3.49\substack{+0.67\\-0.56}$  &  66, 67 \\ 
J1826$-$1334 & $1.20\pm0.18$ & $1.68\pm0.30$ & $0.48^{+0.07}_{-0.06}$ &$\cdots$ &$\cdots$ & $1.67\pm0.13$ & $14.0^{+1.4}_{-1.3}$  & 68, 69 \\ 
J1833$-$1034& $3.22\pm0.05$ & $1.53\pm0.03$ & $80.4^{+2.1}_{-2.0}$ & $\cdots$ & $\cdots$ & $1.82\pm0.02$ & $852^{+14}_{-13}$  & 70 \\ 
J1836$+$5925 & $0.035\pm0.044$ & $1.85\pm0.15$ & $0.28\pm0.03$& $0.064\pm0.009$ & $0.068^{+0.104}_{-0.038}$& $\cdots$ & $\cdots$ & 71 \\ 
J1838$-$0537 & $7.1\pm4.6$ & $1.1\pm0.8$ & $0.79^{+0.49}_{-0.30}$ & $\cdots$ & $\cdots$ &$\cdots$ &$\cdots$  &  72 \\ 
J1838$-$0655 & $7.63\pm0.30$ & $0.79\pm0.06$ & $87.3\pm 2.7$ & $\cdots$ & $\cdots$ & $1.83\pm0.14$ & $22.9^{+2.7}_{-2.5}$  & 73, 74 \\
J1849$-$0001 & $6.65\pm0.70$ & $1.38\pm0.17$ & $70.6\substack{+8.8\\-7.9}$ &$\cdots$& $\cdots$& $1.77\pm0.19$ & $17.8^{+2.9}_{-2.5}$  & 75 \\ 
J1856$+$0113 & $0.86\pm0.26$ & $1.88\pm0.24$ & $0.67\substack{+0.10\\-0.09}$ & $\cdots$&$\cdots$ & $\cdots$&$\cdots$  &  76 \\ 
J1856$+$0245 & $4.68\pm2.39$ & $0.95\pm0.47$ & $0.68^{+0.18}_{-0.14}$ &$\cdots$ &$\cdots$ & $\cdots$&$\cdots$  &  77 \\ 
J1907$+$0602 & $0.89\pm0.37$ & $1.08\pm0.25$ & $0.41\substack{+0.07\\-0.06}$ &$\cdots$  &$\cdots$  & $\cdots$ & $\cdots$  &  78 \\ 
J1930$+$1852 & $2.52\pm0.02$ & $1.45\pm0.09$ & $26.3\pm1.4$ & $\cdots$ & $\cdots$ &$1.95\pm0.01$ & $93.3\pm0.12$  &  79, 80 \\ 
J1932$+$1059 & $0.25\pm0.03$ & $2.72\pm0.11$ & $2.45\substack{+0.17\\-0.16}$ & $\cdots$ & $\cdots$ &  $\cdots$ & $\cdots$ & 81 \\ 
J1952$+$3252  & $0.436\pm0.008$ & $2.06\pm0.04$ & $93.9\pm1.9$ &$\cdots$  &$\cdots$  & $\cdots$ & $\cdots$  & 82 \\ 
J1957$+$5033 & $0.026\pm0.046$ & $1.80\pm0.15$ & $0.22\substack{+0.03\\-0.02}$& $0.055\pm0.009 $ & $2.07^{+5.42}_{-1.21}$ & $\cdots$ & $\cdots$ & 83 \\ 
J2016$+$3711 & $2.38\pm1.19$ & $1.17\pm0.49$& $0.74^{+0.17}_{-0.14}$ & $\cdots$ & $\cdots$ & $1.77\pm0.10$ & $3.84^{+0.77}_{-0.64}$  & 84 \\ 
J2021$+$3651 & $0.94\pm0.04$ & $1.50\pm0.10$ & $1.65\substack{+0.12\\-0.11}$& $0.143\pm0.007$ & $16.75^{+4.76}_{-3.53}$ & $1.53\pm0.04$& $10.5\substack{+0.6\\-0.5}$  & 85 \\ 
J2021$+$4026 & $1.15\pm0.14$ & $1.44\pm0.31$ & $0.24\pm0.04$ & $0.21\pm0.02$ &$6.29^{+2.45}_{-1.57}$ &$\cdots$ &$\cdots$  &  86 \\ 
J2022$+$3842  & $2.29\pm0.19$ & $0.92\pm0.07$ & $6.82\substack{+0.28\\-0.27}$ &$\cdots$ & $\cdots$&$1.06\pm0.14$ & $0.80\substack{+0.11\\-0.10}$  &  87 \\ 
J2043$+$2740 & $0.03\pm0.03$ & $3.23\pm0.40$ & $0.11\pm0.03$& $\cdots$& $\cdots$& $\cdots$& $\cdots$  &  88 \\ 
J2055$+$2539 & $0.17\pm0.14$ & $2.30\pm0.31$ & $0.19\pm0.03$ & $\cdots$& $\cdots$& $\cdots$& $\cdots$  & 89 \\ 
J2225$+$6535 & $0.11\pm0.11$ & $1.83\pm0.21$ & $0.15\pm0.02$ &$\cdots$  &$\cdots$  & $\cdots$ & $\cdots$  & 90 \\ 
J2229$+$6114  & $0.69\pm0.05$ & $1.23\pm0.05$  & $4.73\substack{+0.26\\-0.24}$ & $\cdots$ & $\cdots$ & $1.37\pm0.05$& $10.2\substack{+0.5\\-0.4}$  & 91, 92 \\ 
J2337$+$6151 &$0.34\pm0.10$ &$1.14\pm0.54$  & $0.12\pm0.03$ & $0.14\pm0.02$ & $0.62^{+0.50}_{-0.24}$ & $\cdots$ & $\cdots$  & 93 \\ 
\hline
\end{tabular}
\vspace{-2mm}
\begin{flushleft}
\scriptsize
{\bf Note.} This table includes the 76 RPPs analyzed in this work, and the Crab pulsar+PWN, whose parameters were adopted from the literature.\\
\marka $\myflux$ is the unabsorbed 0.5--8\,keV PL flux in units of $10^{-13}\rm \ erg \ s^{-1}\ cm^{-2}$, and $L_{\rm BB}$ is the bolometric luminosity in units of $10^{31}$\,\lumcgs.\\
\markb References for the source-specific studies compared with our results in Section~\ref{sec3_2}. 1: \citet{Caraveo2010}; 2: \citet{Posselt2012b}; 3: \citet{Slane2004}; 4: \citet{An2019}; 5: \citet{Marelli2013}; 6: \citet{Klingler2016b}; 7: \citet{Willingale2001}; 8: \citet{Weisskopf2011a}; 9: \citet{Chen2006}; 10: \citet{Migani2005}; 11: \citet{Kaaret2001} 12: \citet{Petre2007}; 13: \citet{Rigoselli2018}; 14: \citet{Danilenko2020}; 15: \citet{Danilenko2015}; 16: \citet{Posselt2017}; 17: \citet{Arumugasamy2018}; 18: \citet{Hermsen2018}; 19: \citet{Pavlov2001}; 20: \citet{Kargaltsev2023}; 21: \citet{Maitra2017}; 22: \citet{Acero2013}; 23: \citet{Rigoselli2018}; 24: \citet{Rigoselli2019}; 25: \citet{Becker2004}
    26: \citet{Klingler2022}; 27: \citet{SazParkinson2010}; 28: \citet{Gonzalez2006}; 29: \citet{Posselt2015}; 30: \citet{Pavan2016}; 
    31: \citet{Slane2012}; 32: \citet{Chang2023}; 33: \citet{Hughes2001}; 34: \citet{Bordas2020}; 35: \citet{Szary2017}; 36: \citet{Igoshev2018}; 37: \citet{Hesscollabo2012}; 38: \citet{Chang2012}; 39: \citet{Renaud2010}; 40: \citet{Reynolds2019}; 41: \citet{Kim2020}; 42: \citet{Park2023a}; 43: \citet{Park2023b};  44: \citet{Posselt2012b}; 45: \citet{Pancrazi2012}; 46: \citet{Klingler2016}; 47: \citet{Hu2017}; 48: \citet{An2014}; 49: \citet{Kargaltsev2009}; 50: \citet{Gotthelf2014}; 51: \citet{deVries2021}; 52: \citet{CotiZelati2020}; 53: \citet{Hinton2007}; 54: \citet{Ray2011}; 55: \citet{Rigoselli2022}; 56: \citet{Marelli2014b}; 57: \citet{Gaensler2001}; 58: \citet{Klingler2018}; 59: \citet{Kaspi2001}; 60: \citet{Kargaltsev2007}; 61: \citet{Klingler2020}; 62: \citet{Braje2002};
    63: \citet{Roberts2003}; 64: \citet{Marelli2014}; 65: \citet{Ho2020}; 66: \citet{Karpova2019}; 67: \citet{Burgess2022}; 68: \citet{Pavlov2008}; 69: \citet{Gaensler2003}; 70: \citet{Guest2019}; 71: \citet{Lin2014}; 72: \citet{CotiZelati2020}; 73: \citet{Gotthelf2008}; 74: \citet{Park2025}; 75: \citet{Gagnon2024}; 76: \citet{Zhang2025}; 77: \citet{Nice2013}; 78: \citet{Li2021}; 79: \citet{Temim2010}; 80: \citet{Alford2025}; 81: \citet{Hui2008}; 82: \citet{Li2005}; 83: \citet{Zyuzin2021}; 84: \citet{Matheson2013}; 85: \citet{Woo2023}; 86: \citet{Razzano2023}; 87: \citet{Arumugasamy2014}; 88: \citet{Becker2004}; 89: \citet{Marelli2016}; 90: \citet{Johnson2010}; 91: \citet{Halpern2002ASPC}; 92: \citet{Pope2024}; 93: \citet{Mcgowan2006}\\
\markc Spectral parameters for the Crab pulsar and its nebula were adopted from the literature.\\
\markd The higher temperature component of the 2BB model.\\
\marke Photon index above the break energy $E_{\rm b} = 2.12 \pm 0.07$\,keV; below $E_{\rm b}$, $\Gamma=1.46\pm 0.01$.\\
\markf ``B'' and ``Q'' denote the radio-bright and radio-quiet spectral modes, respectively \citep[][]{Rigoselli2019}. These two modes were treated as distinct entries for our correlation study, following C23.\\
\end{flushleft}
\end{table*}

These default pulsar extraction regions were further adjusted to accommodate the specifics of individual sources (Table~\ref{tab2}). For pulsars with a bright surrounding nebula, we utilized smaller regions to minimize contamination from the diffuse emission. When pile-up was present in Chandra TE observations of bright pulsars, we used annular source regions to exclude the severely affected core, guided by the CIAO \texttt{pileup\_map} script. Alternatively, for sources observed in CC mode, where pile-up is negligible, we analyzed the data using rectangular box regions. For off-axis observations, elliptical extraction regions were employed to account for the point spread function distortion. Background regions were also adjusted based on the environment.

For PWN analyses, the source regions were selected by visual inspection to encompass the observed extent and morphology of the bright nebula. Contamination by the central pulsar was minimized by excising a $R=2''\textrm{--}6''$ (Chandra) or $R=16''$ (XMM-Newton) circle depending on its brightness. Background regions were carefully selected from source-free areas within the same detector chip as the target. Contaminating sources were excluded from both the source and background regions.

After spectral extraction, ancillary response files and redistribution matrix files were generated via \texttt{specextract} (Chandra) and \texttt{arfgen}/\texttt{rmfgen} (XMM-Newton). We then grouped the spectra based on photon statistics and fit them within \texttt{XSPEC}. Bright pulsars and PWNe were grouped to $\ge 20$ counts per bin and fit using the $\chi^2$ statistic. Faint sources were grouped to either $1$ or $\ge 5$ counts per bin and fit employing the $C$ statistic \citep{Cash1979} or the $l$ statistic \citep{Loredo92}, respectively (see the ``Bin'' column in Table~\ref{tab2}). This was done to maximize the sample size and account for differences in data quality. We verified that these distinct binnings and statistical approaches resulted in consistent parameter values using bright sources.

When both pulsar and PWN components were detected, their spectra were fit jointly with a common hydrogen column density ($N_{\rm H}$). Separate or frozen $N_{\rm H}$ values were permitted if justified; e.g., see \citet{Posselt2012} for PSR~J1456$-$6843. Pulsar spectra were initially fit with an absorbed blackbody (BB) or power-law (PL) model, yielding the BB temperature ($kT$) and bolometric luminosity ($L_{\rm BB}$), or the PL photon index ($\Gamma$) and flux. However, composite models (e.g., BB$+$PL) were employed if the additional component was statistically justified ($F$-test probability $p_F<0.0027$). PWN spectra were modeled using an absorbed PL. While a single PL represents a spatially averaged spectrum that cannot capture the known spatial variation within a PWN, it provides basic parameters for our population study. Galactic absorption was modeled using \texttt{wilm} abundances \citep{Wilm2000} and \texttt{vern} photoionization cross-sections \citep{Verner1996}. The resulting best-fit parameters and their $1\sigma$ uncertainties are compiled in Table~\ref{tab3}.

\begin{figure*}
\begin{center}
\begin{tabular}{ccccc}
\includegraphics[width=1.37 in]{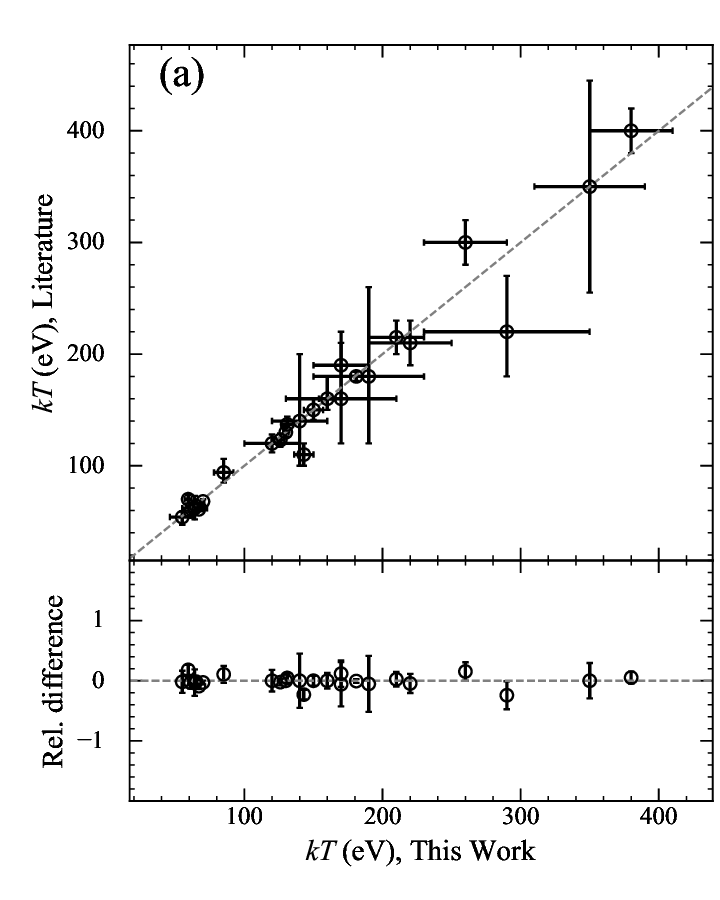}
\includegraphics[width=1.37 in]{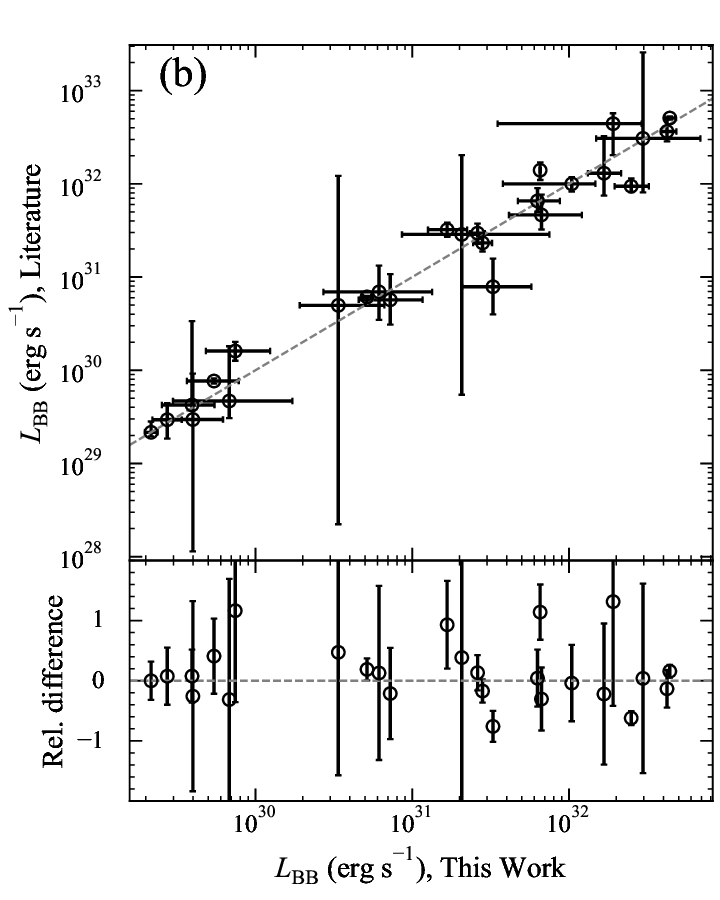}
\includegraphics[width=1.37 in]{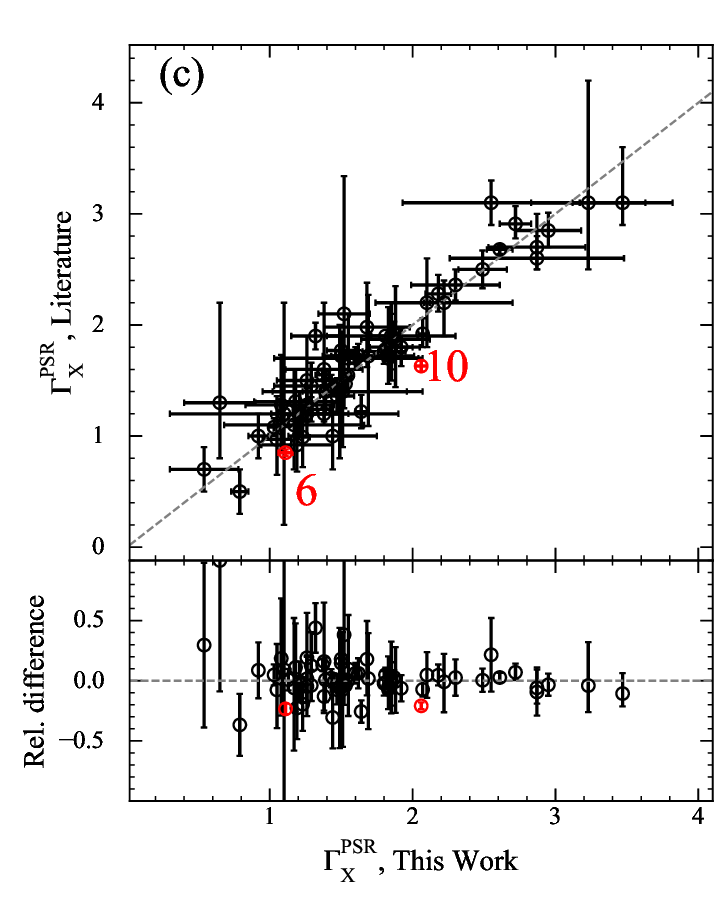}
\includegraphics[width=1.37 in]{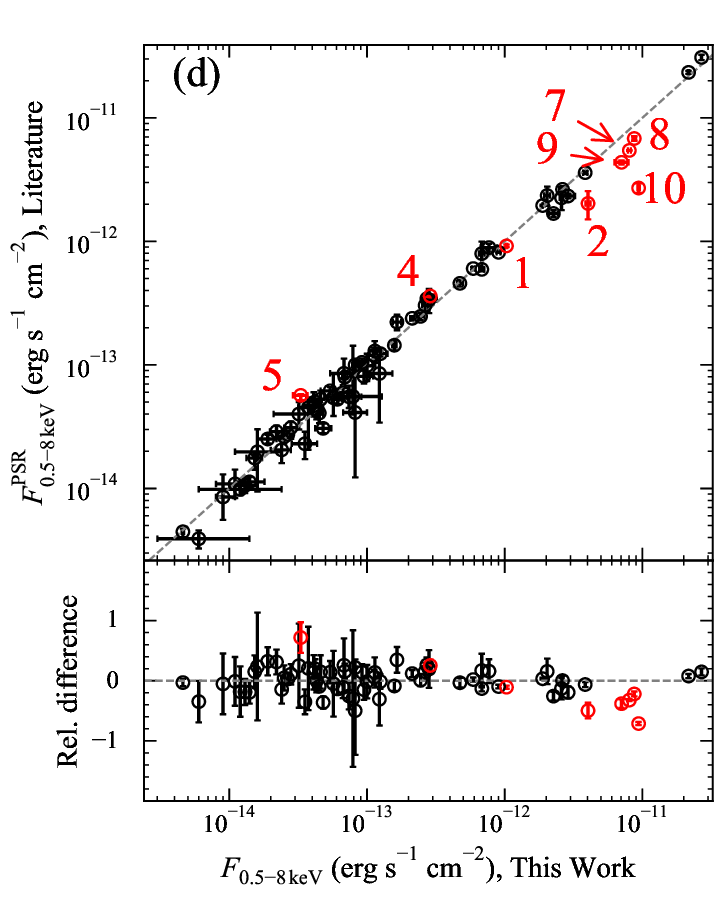}
\includegraphics[width=1.37 in]{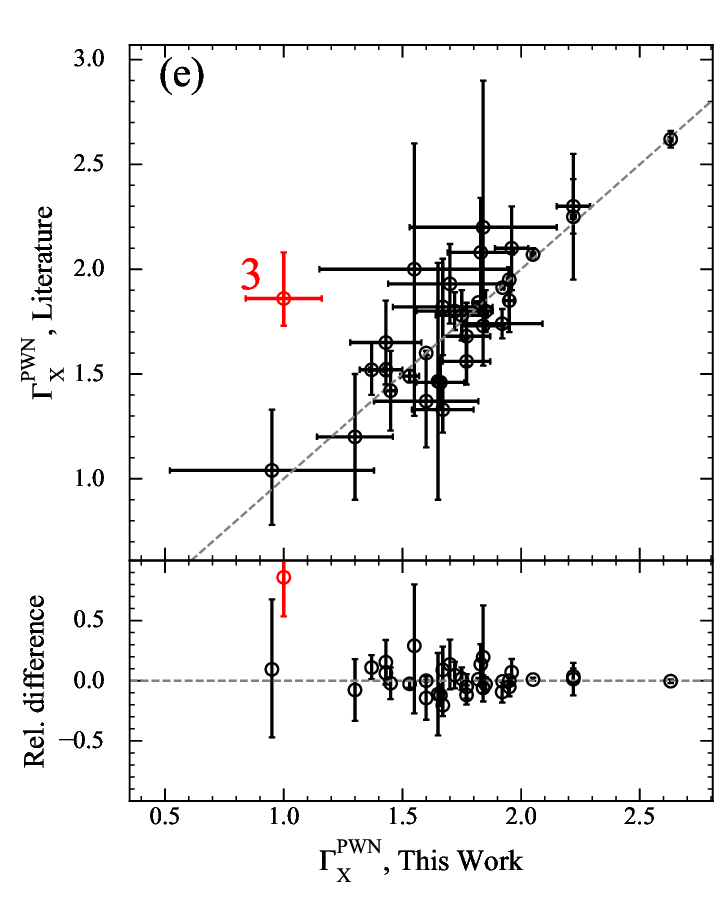} \\
\includegraphics[width=1.37 in]{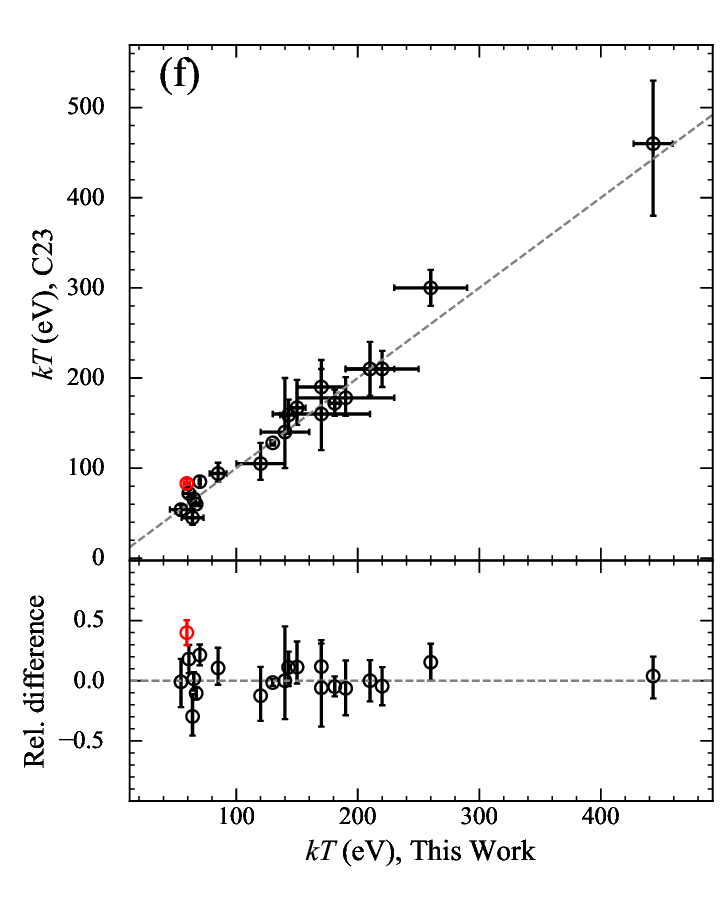}
\includegraphics[width=1.37 in]{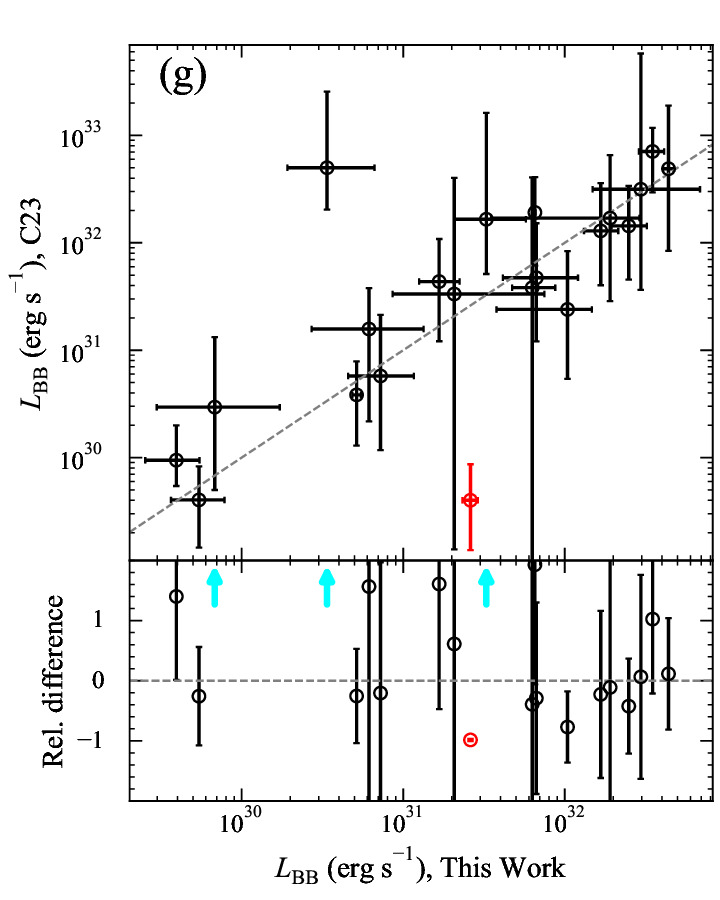}
\includegraphics[width=1.37 in]{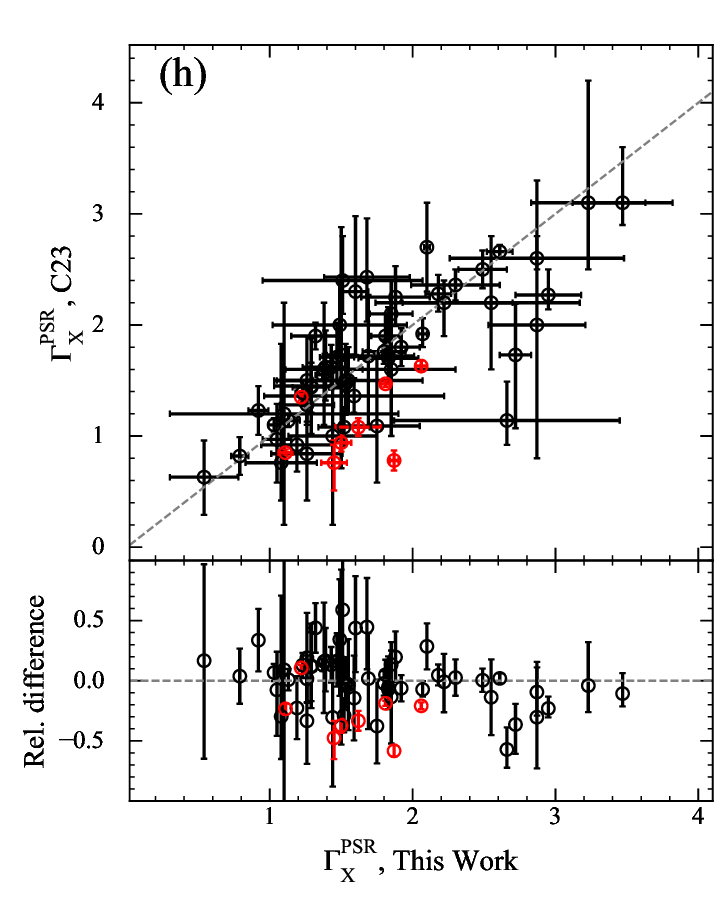}
\includegraphics[width=1.37 in]{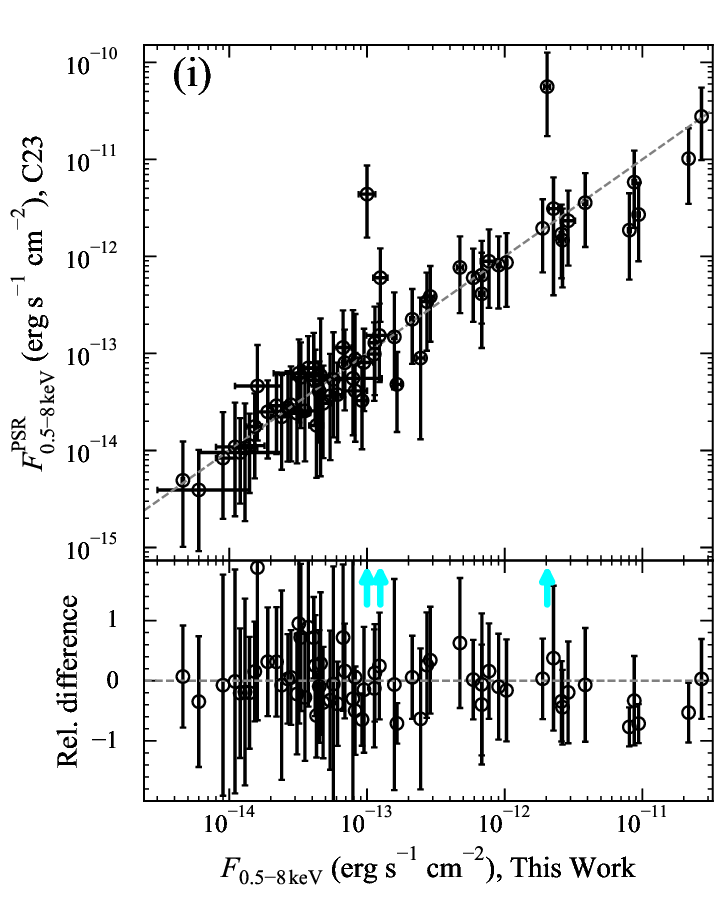}
\includegraphics[width=1.37 in]{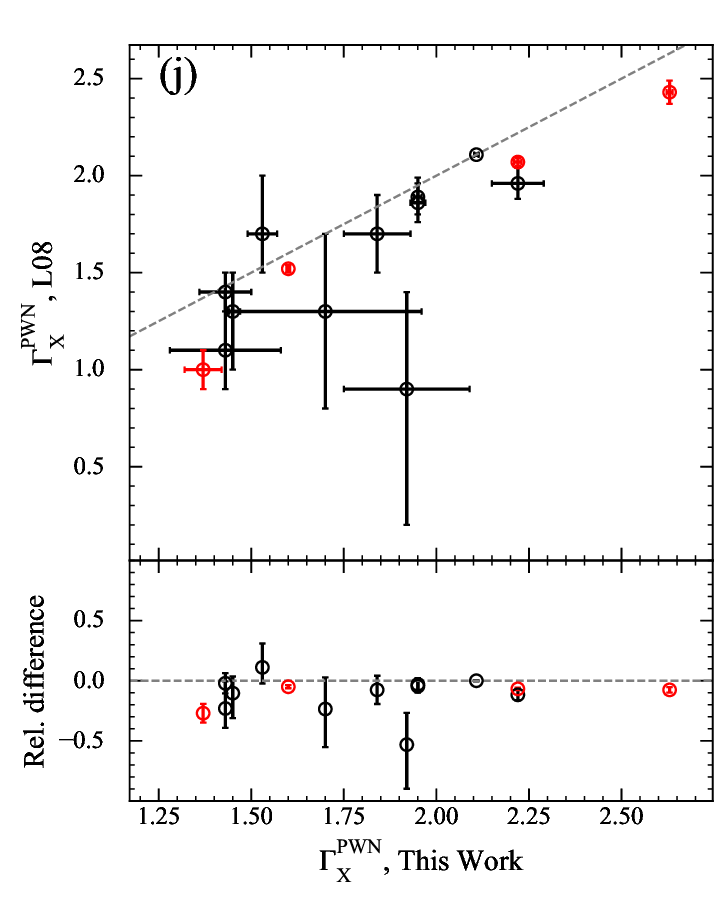}\\
\end{tabular}
\vspace{-5 mm}
\end{center}
\caption{Comparisons of pulsar and PWN spectral parameters. Panels (a)--(e) compare our best-fit values with source-specific literature measurements for individual sources: pulsar BB temperature $kT$ (a), BB luminosity $L_{\rm BB}$ (b), photon index $\Gamma$ (c), unabsorbed PL flux $\myflux$ (d), and PWN $\Gamma$ (e). Red points mark sources where our parameters deviate from dedicated studies by $>3\sigma$, with labels corresponding to the sources described in Section~\ref{sec3_2}. Panels (f)--(j) compare our results with values from previous population catalogs \citep[][L08 and C23, respectively]{Li2008,Chang2023} for pulsar $kT$ (f), $L_{\rm BB}$ (g), $\Gamma$ (h), $\myflux$ (i), and PWN $\Gamma$ (j). Note that C23 catalog incorporated a 40\% distance uncertainty into the \myflux\ and $L_{\rm BB}$ values. The dashed lines denote identity and the bottom panels display relative differences. The $y$-axis range of the bottom panels have been adjusted for legibility; data points falling outside the range are indicated by cyan arrows.}
\label{fig1}
\end{figure*}

\subsection{Comparison with Previous Results}
\label{sec3_2}
In Figure~\ref{fig1}, we compare our updated measurements (Table~\ref{tab3}) with those available from source-specific literature (listed in the ``Ref.'' column of Table~\ref{tab3}) as well as the catalogs of \citet[][hereafter L08]{Li2008} and C23. Several caveats apply when comparing spectral parameters across different studies. 

First, the literature often reports PL flux values in different energy bands or without correcting for the interstellar absorption. Although converting these values to an unabsorbed 0.5--8\,keV PL flux ($\myflux$) is straightforward, translating their associated uncertainties is complicated by parameter covariance. In such cases, we scaled the reported flux uncertainties by the same conversion factor applied to the flux values. When flux uncertainties were not reported in the literature, we scaled our own measurement uncertainties by the relative exposure times. Similarly, we converted the 0.5--8\,keV PL luminosities reported by C23 back into unabsorbed flux values.

Second, for BB components, references (including C23) frequently report $kT$ and the BB radius ($R_{\rm BB}$) with their uncertainties. Because covariance between $kT$ and $R_{\rm BB}$ complicates uncertainty estimation for $L_{\rm BB}$, we estimated its upper and lower bounds by varying $kT$ and $R_{\rm BB}$ in opposite directions within their uncertainties to account for their anti-correlation. If BB flux values were provided instead of $L_{\rm BB}$ or $R_{\rm BB}$, we converted the flux and its uncertainties into bolometric luminosities. Third, for PWNe with spatially varying spectra (resulting in multiple $\Gamma$ values in the literature), we used the reported range for the comparison. Given these caveats, the comparisons in Figure~\ref{fig1} should be regarded as approximate guides rather than precise evaluations.

Although the substantially expanded dataset analyzed in this work significantly improved the measurement uncertainties and refined the spectral models for many sources, our refined best-fit parameters for both the pulsars and their associated PWNe are generally in good agreement with the dedicated studies (Figure~\ref{fig1}a--e). However, for sources with loosely constrained spectral parameters (e.g., hard $\Gamma_{\rm X}^{\rm PSR}$ sources in Figure~\ref{fig1}c), revisions were larger, although they remain within statistical uncertainties. These variations stem from expanded datasets, improved $N_{\rm H}$ constraints (derived from our joint pulsar and PWN analyses), and changes in spectral model selection. These likely account for the apparently larger relative differences in $\Gamma_{\rm X}^{\rm PSR}$ for these hard sources. 

Values from the L08 and C23 catalogs (Figure~\ref{fig1}f--j) are also broadly consistent with our measurements, albeit displaying larger scatter. We note that the \myflux\ and $L_{\rm BB}$ values from C23 include an additional 40\% uncertainty associated with distance errors. Additionally, we have omitted a direct comparison of PWN fluxes, as our spatial extraction regions differ from those adopted in the literature or L08.

Despite the broad overall agreement, discrepancies are apparent for several sources. We have marked sources (red in Figure~\ref{fig1}) where our results differ from previous reports at a confidence level of $>3\sigma$. For the individual source-specific studies, these outliers are primarily driven by differences in analysis methods including pile-up mitigation and background selection which we discuss in detail below. Conversely, the exact origin of the discrepancies with the L08 and C23 catalogs is unclear because those works did not provide analysis details; however, it should be noted that C23 included a BB component for many pulsars where our analysis does not statistically favor its addition. Therefore, we mark these discrepant catalog (L08 and C23) sources in the figures for completeness but omit them from the individual discussions below.
\begin{enumerate}
\item \textbf{PSR J0205$+$6449:} This bright X-ray pulsar is associated with the PWN 3C~58. \citet{Slane2004} modeled a 317\,ks Chandra dataset using a BB$+$PL model with an unabsorbed 0.5--10\,keV PL flux of $1.02\times 10^{-12}$\,\fluxcgs, while neglecting mild pile-up effects. We analyzed an expanded 595\,ks archival Chandra dataset, excising the central $0.5''$ core to mitigate pile-up, and found a $\sim 10$\% higher PL flux; the remaining parameters are consistent with those of \citet{Slane2004}. We confirm that this flux discrepancy arises from uncorrected pile-up in the earlier work; reanalyzing our data without core excision reproduced the lower flux reported by \citet{Slane2004}.

\item \textbf{PSR J1400$-$6325:} Using a short 5\,ks Chandra observation and neglecting pile-up, \citet{Renaud2010} inferred an unabsorbed 2--10\,keV pulsar flux of $(1.95\pm0.5)\times 10^{-12}$\,\fluxcgs. We note that their background region might encompass a bright knot \citep[only revealed by deeper observations;][]{Reynolds2019}, resulting in background oversubtraction. Our analysis of a significantly larger 436\,ks Chandra dataset avoided this knot during background selection and accounted for pile-up by excising the bright core ($R=0.5''$). This yielded a factor of two higher pulsar flux than the previous measurement. An analysis without core excision reproduced the lower flux of the earlier study, confirming that the discrepancy is primarily driven by pile-up effects.  

\item \textbf{PSR J1718$-$3825:} Our analysis of 50\,ks Chandra observations of the associated PWN yielded $\Gamma=1.00\pm0.16$ using an elliptical extraction region ($20''\times 15''$). This value is significantly harder than $\Gamma=1.86^{+0.22}_{-0.13}$ measured within a larger outer annulus ($R=19''\textrm{--}60''$) using a 22\,ks XMM-Newton exposure \citep{Hinton2007}. This discrepancy is likely due to the difference in the regions, as the inner regions of PWNe generally exhibit spectrally harder emission.

\item \textbf{PSR J1741$-$2054:} Using 71\,ks of XMM-Newton and 49\,ks of Chandra data, \citet{Marelli2014b} characterized the pulsar spectrum with a BB$+$PL model, inferring $kT=60.9\pm1.6$\,eV, $\Gamma=2.68\pm0.04$, and an absorption-corrected 0.3--10\,keV PL flux of $(5.47\pm0.13)\times 10^{-13}$\,\fluxcgs. Note that the XMM-Newton data includes contamination from the compact bow-shock PWN in the immediate vicinity of the pulsar. Our analysis of an expanded 331\,ks Chandra dataset revealed that the spectrum statistically favors a 2BB$+$PL model over the BB$+$PL model ($p_{\rm F} \sim 10^{-8}$), with the second thermal component having $kT=0.42\pm0.04$\,keV. Accounting for this additional thermal component and the PWN contamination resulted in an inferred PL flux that is $\sim 20$\% lower than the value reported by \citet{Marelli2014b}.

\item \textbf{PSR J1809$-$1917:} Using 405\,ks of Chandra data, \citet{Klingler2020} modeled the pulsar with a BB$+$PL model ($kT=0.19\pm0.03$\,keV, $\Gamma=1.28\pm0.15$, and an unabsorbed 0.5--8\,keV flux of $5.67\times 10^{-14}$\,\fluxcgs). We analyzed an expanded 565\,ks Chandra dataset and inferred a $\sim40$\% lower flux for the pulsar. This discrepancy likely arises because \citet{Klingler2020} extracted their background far from the pulsar$+$PWN system \citep[as noted in their earlier work,][]{Klingler2018b}, thereby underestimating PWN contamination. Reanalyzing our dataset using their background region reproduced the higher pulsar flux value.

\item \textbf{PSR J1813$-$1246:} By jointly analyzing 50\,ks of Chandra, 100\,ks of XMM-Newton, and 26\,ks of Suzaku data, \citet{Marelli2014} fit the pulsar spectrum with a single PL ($\Gamma=0.85\pm0.03$), noting a tentative hint of a thermal component ($p_F=0.003$). However, the inclusion of lower-spatial-resolution Suzaku data likely introduced systematic errors from a contaminating point source located $\sim50''$ north. To avoid this, we reanalyzed only the Chandra and XMM-Newton data, adopting a smaller XMM-Newton extraction aperture than the $R=25''$ region used by \citet{Marelli2014}. This cleaner dataset firmly established the presence of the thermal component ($p_F \approx 2 \times 10^{-7}$), resulting in distinct $\Gamma$ value compared to the previous work.

\item \textbf{PSR J1833$-$1034:} Because this pulsar+PWN (G21.5$-$0.9) system serves as a standard X-ray calibration source, it has extensive archival coverage. A comprehensive analysis of 786\,ks of Chandra data by \citet{Guest2019} yielded a pulsar PL index of $\Gamma=1.54\pm0.02$ but neglected pile-up. To address this issue, we reanalyzed only the 1/8 sub-array Chandra exposures (pile-up fraction of $\lapp 1$\%) and found a $\sim 40\%$ higher pulsar flux. We verified that this discrepancy was driven by pile-up; analyzing a full-frame observation without applying pile-up corrections reproduced the lower flux reported by \citet{Guest2019}.

\item \textbf{PSR J1838$-$0655:} Utilizing 20\,ks of off-axis Chandra data, \citet{Gotthelf2008} measured a pulsar photon index of $\Gamma=0.5\pm0.2$ and an unabsorbed 2--10\,keV flux of $8.8\times 10^{-12}$\,\fluxcgs. Our analysis of an expanded 74\,ks Chandra dataset yielded a 30\% higher pulsar flux, while the remaining spectral parameters are in good agreement with the prior study. Although this flux discrepancy is modest, its origin remains unclear, as our analysis using various source and background extraction regions does not reproduce the lower flux reported by \citet{Gotthelf2008}.

\item \textbf{PSR J1849$-$0001:} Analyzing 131\,ks Chandra observations of this bright X-ray pulsar, \citet{Gagnon2024} measured $\Gamma=1.20\pm0.07$ and an unabsorbed 0.5--7\,keV flux of $3.9^{+1.3}_{-1.5}\times 10^{-12}$\,\fluxcgs\ by incorporating the \texttt{pileup} spectral model, noting that their fit parameters were insensitive to whether the model was applied. We reanalyzed the same dataset but mitigated photon pile-up by excising the central $1''$ core rather than relying on model corrections. Our inferred pulsar flux is in good agreement with the imaging- and timing-based results of \citet{Kim2024a}, but is $\sim 60\%$ higher than that of \citet{Gagnon2024}. An analysis without core excision reproduced their lower flux value, demonstrating that the discrepancy stems from the different pile-up correction methods.

\item \textbf{PSR J1952$+$3252:} Modeling 74\,ks of Chandra data, \citet{Li2005} fit the pulsar spectrum with a BB$+$PL model ($kT=0.13\pm0.02$\,keV, $\Gamma=1.63\pm0.05$, and $\myflux=2.7\times 10^{-12}$\,\fluxcgs) but neglected modest photon pile-up. We reanalyzed the same dataset, excising the central $1''$ core to mitigate these effects. We found that the spectrum is well described by a single, softer PL with a higher overall flux. An analysis of the data without core excision reproduced the previous BB$+$PL results, indicating that the apparent thermal component and lower flux are artifacts of uncorrected photon pile-up.
\end{enumerate}

Given that our updated parameters could significantly alter the previously identified empirical correlations \citep[e.g.,][L08, C23]{Hsiang2021,Xu2025,Aravindaraj2026}, we perform a revised correlation analysis in the following section.

\section{Correlation Analysis} 
\label{sec4}
We investigated the empirical correlations between pulsars' spin-down characteristics and the observed multi-wavelength emission properties of both the pulsar and its associated PWN. The spin-down parameters considered are $P$, $\dot{P}$, the spin-down power ($\dot E_{\rm SD}\propto P^{-3}\dot{P}$), the characteristic age ($\tau_c\propto P \dot{P}^{-1}$), the surface dipolar magnetic field strength ($B_S \propto P^{0.5} \dot{P}^{0.5}$), the magnetic field strength at the light cylinder ($B_{\rm lc} \propto P^{-2.5} \dot{P}^{0.5}$), and the induced electric field at the polar cap ($E_{\rm pc} \propto P^{-1}\dot{P}^{0.5}$).

For the emission properties, we used the spectral parameters of the pulsars and PWNe across multiple bands. For the pulsars, we adopted our best-fit PL and BB parameters in the X-ray band (Table~\ref{tab3}), and literature values modeled with an exponentially cutoff PL in the gamma-ray band \citep[$\Gamma_{\rm 100}$, $E_{\rm peak}$, $b_{\rm free}$, and $d_p$ in][]{Smith2023}. For the PWNe, we used the PL parameters in the X-ray (Table~\ref{tab3}) and TeV bands (from the literature; see Section~\ref{sec2}). The PL components are characterized by their luminosity ($L_{i}^{j}$) and photon index ($\Gamma_{i}^{j}$), where the subscript $i$ denotes the energy band (X, G, and T for X-ray, Fermi-LAT GeV, and TeV, respectively) and the superscript $j$ indicates the emission component (PSR or PWN). The non-thermal X-ray, GeV, and TeV luminosities are evaluated in the 0.5--8.0\,keV, 100\,MeV--100\,GeV, and 1--10\,TeV energy bands, respectively. For pulsars requiring multiple BB components, we selected the dominant (i.e., higher-luminosity) component. We treated the radio-bright and quiet modes of PSR~J0946$+$0951 as distinct sources for the correlation study, as done by C23. Similarly, because HESS~J1809$-$193 is associated with two X-ray PWNe, we treated it as two distinct entries in our sample (Table~\ref{tab2}).

\begin{figure*}[!ht]
  \centering
  \includegraphics[width=6.2 in]{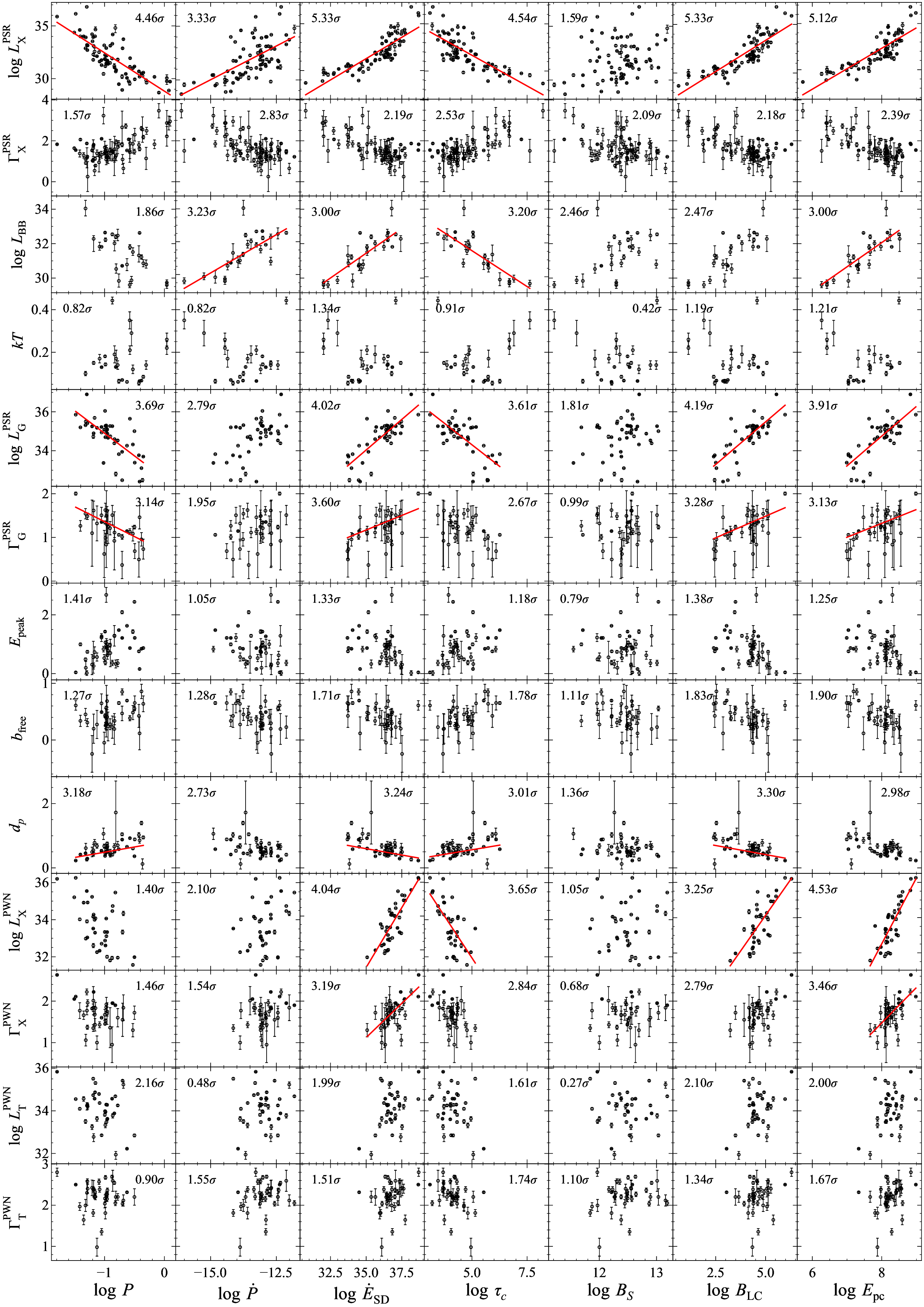}
  \vspace{-1 mm}
  \caption{Scatter plots showing the correlations between pulsar spin parameters and multi-wavelength emission properties. The corresponding statistical significance of the correlation is annotated in each panel. For pairs exhibiting a statistically significant correlation ($\ge 3\sigma$), the best-fit linear function is indicated by a solid red line.\label{fig2}}
\end{figure*}

Note that we adopted logarithmic scales for luminosities and timing parameters, but used linear scales for all the other parameters (PL indices, $kT$, $b_{\rm free}$, $d_p$, and $E_{\rm peak}$) following previous correlation studies (e.g., C23). We explicitly show the ``$\log$'' symbol only in the scatter plots and omit it elsewhere for brevity. Additionally, we incorporated an additional 40\% uncertainty into the luminosities to reflect distance errors \citep[e.g.,][]{Chang2023}, although we do not display this uncertainty in our figures (Figures~\ref{fig2}, \ref{fig4}, and \ref{fig5}) for clarity.

We evaluated correlations for each parameter pair using the weighted Kendall's $\tau$ statistic \citep[$\tau_w$; e.g., see][]{Shieh1998} to account for measurement uncertainties. Following \citet{Vigna2015}, we adopted an additive hyperbolic weighting scheme, ranking the data by their relative measurement uncertainties. The statistical uncertainty on $\tau_w$ was estimated by a permutation test. Additionally, to account for the substantial scatter in the data, we conducted simulations, generating $10,000$ resampled datasets per pair based on the measured values and their uncertainties. The standard deviation of the resulting $\tau_w$ distribution was added in quadrature to the permutation uncertainty to determine the overall correlation significance. We verified that alternative weighting schemes (e.g., error or variance weighting) do not significantly change our results.

For comparisons with previous correlation studies, we also applied Pearson or Spearman correlation analyses to our data, finding that these methods yield results consistent with those from (unweighted) Kendall's $\tau$ analysis \citep[][]{Kendall1938,Lin2018}. The application of weighting ($\tau_w$) and simulations modestly alters the correlation significance for quantities where uncertainties vary substantially across measurements (see Section~\ref{sec4_1}).

\begin{table}[t]
\scriptsize
\centering
\caption{Best-fit linear function parameters {\bf and their 90\% confidence intervals} for significantly correlated pairs of emission vs. spin-down properties}
\label{tab4}
\begin{tabular}{l|cc}
\hline
Pairs & $a$ & $b$ \\ \hline
$L_{\rm X}^{\rm PSR}$-$P$	&	$-3.74_{-0.21}^{+0.22}$	&	$27.80_{-0.20}^{+0.20}$	\\
$L_{\rm X}^{\rm PSR}$-$\dot{P}$	&	$1.13_{-0.10}^{+0.10}$	&	$45.99_{-1.31}^{+1.34}$	\\
$L_{\rm X}^{\rm PSR}$-$\dot{E}_{\rm SD}$	&	$0.89_{-0.05}^{+0.05}$	&	$-0.60_{-1.75}^{+1.82}$	\\
$L_{\rm X}^{\rm PSR}$-$\tau_c$	&	$-1.17_{-0.08}^{+0.08}$	&	$36.56_{-0.10}^{+0.10}$ \\
$L_{\rm X}^{\rm PSR}$-$B_{\rm lc}$	&	$1.28_{-0.07}^{+0.07}$	&	$26.10_{-0.30}^{+0.28}$	\\
$L_{\rm X}^{\rm PSR}$-$E_{\rm pc}$	&	$2.09_{-0.12}^{+0.12}$	&	$14.67_{-0.97}^{+0.99}$	\\
$L_{\rm BB}$-$\dot{P}$	&	$0.72_{-0.24}^{+0.23}$	&	$43.53_{-3.32}^{+3.14}$	\\
$L_{\rm BB}$-$\dot{E}_{\rm SD}$	&	$0.64_{-0.12}^{+0.13}$	&	$8.45_{-4.69}^{+4.35}$	\\
$L_{\rm BB}$-$\tau_c$	&	$-0.90_{-0.21}^{+0.20}$	&	$35.30_{-0.95}^{+1.05}$	\\
$L_{\rm BB}$-$E_{\rm pc}$	&	$1.54_{-0.29}^{+0.33}$	&	$19.09_{-2.62}^{+2.19}$	\\
$L_{\rm G}^{\rm PSR}$-$P$	&	$-2.66_{-0.33}^{+0.33}$	&	$31.53_{-0.34}^{+0.32}$	\\
$L_{\rm G}^{\rm PSR}$-$\dot{E}_{\rm SD}$	&	$0.72_{-0.08}^{+0.08}$	&	$7.99_{-2.84}^{+2.93}$	\\
$L_{\rm G}^{\rm PSR}$-$\tau_c$	&	$-1.03_{-0.13}^{+0.13}$	&	$38.68_{-0.58}^{+0.61}$	\\
$L_{\rm G}^{\rm PSR}$-$B_{\rm lc}$	&	$1.03_{-0.11}^{+0.11}$	&	$29.87_{-0.46}^{+0.48}$	\\
$L_{\rm G}^{\rm PSR}$-$E_{\rm pc}$	&	$1.77_{-0.21}^{+0.22}$	&	$19.96_{-1.74}^{+1.67}$	\\
$\Gamma_{\rm G}^{\rm PSR}$-$P$	&	$-0.68_{-0.03}^{+0.03}$	&	$0.68_{-0.03}^{+0.03}$	\\
$\Gamma_{\rm G}^{\rm PSR}$-$\dot{E}_{\rm SD}$	&	$0.13_{-0.01}^{+0.01}$	&	$-3.50_{-0.19}^{+0.19}$	\\
$\Gamma_{\rm G}^{\rm PSR}$-$B_{\rm lc}$	&	$0.20_{-0.01}^{+0.01}$	&	$0.50_{-0.03}^{+0.03}$	\\
$\Gamma_{\rm G}^{\rm PSR}$-$E_{\rm pc}$	&	$0.32_{-0.01}^{+0.01}$	&	$-1.22_{-0.10}^{+0.10}$	\\
$d_{\rm p}$-$P$	&	$0.33_{-0.01}^{+0.01}$	&	$0.81_{-0.01}^{+0.01}$	\\
$d_{\rm p}$-$\dot{E}_{\rm SD}$	&	$-0.097_{-0.001}^{+0.001}$	&	$3.36_{-0.05}^{+0.05}$	\\
$d_{\rm p}$-$\tau_c$	&	$0.114_{-0.002}^{+0.002}$	&	$-0.01_{-0.01}^{+0.01}$	\\
$d_{\rm p}$-$B_{\rm lc}$	&	$-0.113_{-0.002}^{+0.002}$	&	$0.98_{-0.01}^{+0.01}$	\\
$L_{\rm X}^{\rm PWN}$-$\dot{E}_{\rm SD}$	&	$1.43_{-0.15}^{+0.15}$	&	$-19.97_{-5.80}^{+5.72}$	\\
$L_{\rm X}^{\rm PWN}$-$\tau_c$	&	$-1.95_{-0.22}^{+0.23}$	&	$40.66_{-0.92}^{+0.91}$	\\
$L_{\rm X}^{\rm PWN}$-$B_{\rm lc}$	&	$1.62_{-0.20}^{+0.20}$	&	$25.94\pm0.65$	\\
$L_{\rm X}^{\rm PWN}$-$E_{\rm pc}$	&	$3.96_{-0.39}^{+0.39}$	&	$0.01_{-3.28}^{+3.19}$	\\
$\Gamma_{\rm X}^{\rm PWN}$-$\dot{E}_{\rm SD}$	&	$0.329_{-0.003}^{+0.003}$	&	$-10.41_{-0.12}^{+0.12}$	\\
$\Gamma_{\rm X}^{\rm PWN}$-$E_{\rm pc}$	&	$0.85_{-0.01}^{+0.01}$	&	$-5.34_{-0.08}^{+0.07}$	\\
\hline	
\end{tabular}
\end{table}

For correlations exceeding a significance of $3\sigma$ ($p$-value $< 2.7 \times 10^{-3}$), we performed a weighted least-squares fit to the relation:
\begin{equation}
\mathscr{P}_1 = a \mathscr{P}_2 + b,
\label{eq:eq_1}
\end{equation}
where $\mathscr{P}_1$ and $\mathscr{P}_2$ represent the correlated properties. To account for asymmetric measurement errors, we generated $10,000$ resampled datasets based on the measured values and their uncertainties, performing a weighted least-squares fit for each iteration. We report the mean and 90\% confidence interval of the resulting parameter distributions in Table~\ref{tab4}.

\begin{figure}[t!]
\includegraphics[width=86 mm]{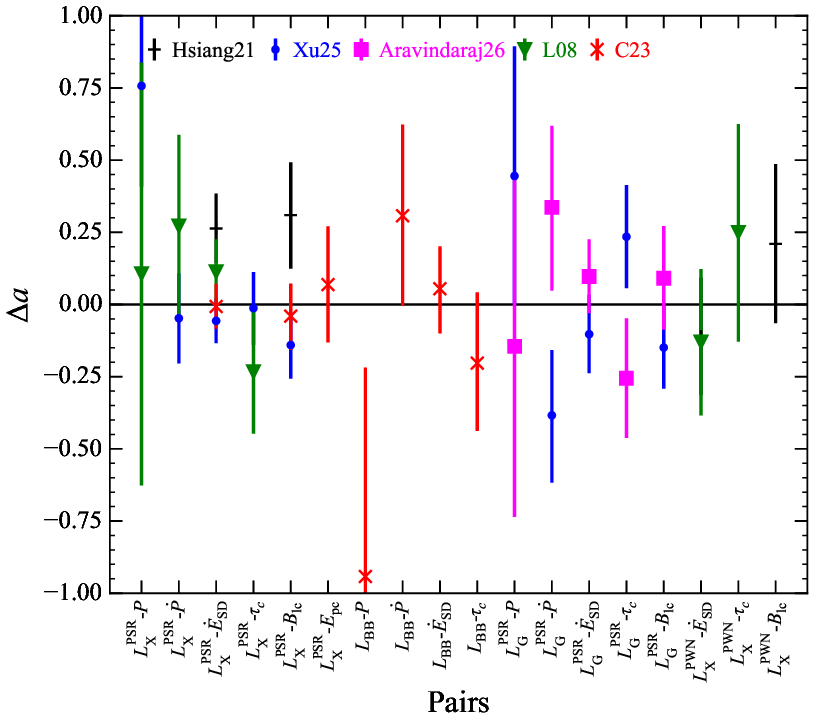}
\caption{Comparison of the fitted slopes ($a$) for the correlation trends across various population studies. Differences between our measurements and results reported in previous works \citep[black, blue, magenta, green, and red for][L08, C23, respectively]{Hsiang2021, Xu2025, Aravindaraj2026} are shown for parameter pairs with published slopes.}
\label{fig3}
\end{figure}

\subsection{Correlations Between the Spin-inferred Parameters and Emission Properties}
\label{sec4_1}

\begin{figure*}[t!]
\includegraphics[width=180 mm]{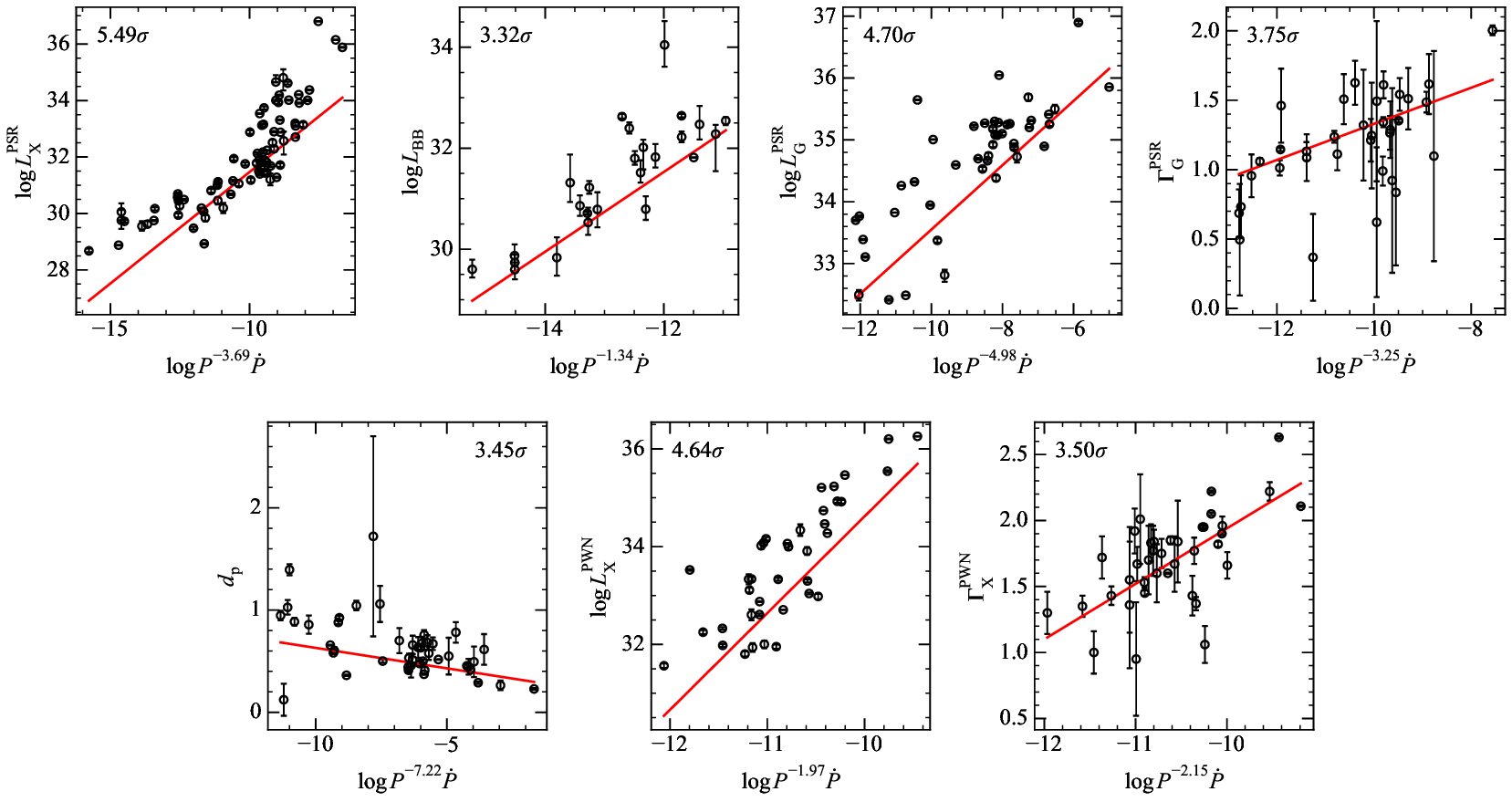}
\caption{Correlations between emission properties and the generalized spin-down parameter $\log (P^{\alpha}\dot{P}^{\beta})$. The solid line in each panel denotes the corresponding best-fit linear function {\bf obtained from weighted least-squares regression}.
\label{fig4}}
\end{figure*}

We performed a correlation study for each parameter pair; the resulting correlation significances and the best-fit parameters for the correlation trends (Equation~\ref{eq:eq_1}) are presented in Figure~\ref{fig2} and Table~\ref{tab4}. The scatter plots clearly show that RPPs across a wide range of $\dot{E}_{\rm SD}$ and $\tau_c$ exhibit detectable X-ray emission, whereas only young and energetic sources emit GeV gamma rays and host bright PWNe detectable by current X-ray and/or TeV observatories. Several emission properties show significant correlations ($>3\sigma$) with the timing parameters, particularly with $\dot{E}_{\rm SD}$, $B_{\rm lc}$, and $E_{\rm pc}$. 

We note that in some cases, a few outliers alter the correlation significance; e.g., the correlation between $d_p$ and $E_{\rm pc}$ strengthens to $\gapp 3\sigma$ upon omitting PSR~J0922$+$0638, whose gamma-ray spectrum is poorly constrained (i.e., other gamma-ray spectral parameters for this pulsar remain undetermined).

Our results for the correlations are broadly consistent with those reported in previous population studies \citep[e.g.,][L08, C23]{Hsiang2021, Xu2025, Aravindaraj2026} as shown in Figure~\ref{fig3}, which compares best-fit slopes ($a$ in Equation~\ref{eq:eq_1}) for several significantly-correlated trends. However, we do not observe a significant correlation between $\Gamma_{\rm X}^{\rm PSR}$ and the spin parameters (e.g., C23), likely resulting from the weighting employed in our correlation study (previous studies did not adopt weighted correlations). This is because low-uncertainty $\Gamma_{\rm X}^{\rm PSR}$ points, contributing more to the correlation, do not exhibit a strong trend with the spin parameters (Figure~\ref{fig2}). We verified that $\Gamma_{\rm X}^{\rm PSR}$ shows significant correlations with the spin parameters in a correlation study without weighting.
Other minor discrepancies in the specific correlation coefficients and slopes also arise from differences in sample sizes, updated spectral parameters, and the statistical methods employed. We note that L08 derived two sets of slope values, with and without accounting for observational uncertainties, which are generally consistent with each other. For the comparisons in Figure~\ref{fig3}, we adopted the values derived without considering observational uncertainties.

A notable feature in our results is the non-linear behavior observed in the correlation trends for $L_{\rm X}^{\text{PSR}}$ when plotted against certain spin parameters such as $\dot E_{\rm SD}$ (also noted by C23). To quantify this non-linearity, we fit the $\dot{E}_{\rm SD}$-$L_{\rm X}^{\text{PSR}}$ trend with a broken linear function. An $F$ test strongly favors this broken linear function over a single linear fit at a significance level of $4.5\sigma$. We further verified this by employing simulations, which also favored the broken-line model at a $3.7\sigma$ confidence level. The best-fit broken linear function exhibits PL indices of $0.47_{-0.40}^{+0.27}$ and $1.83_{-0.54}^{+0.66}$ below and above a break at $\dot{E}_{\rm SD}=10^{35.95_{-1.45}^{+0.94}}$\,\lumcgs, respectively, where the best-fit parameter values and their uncertainties represent the averages and 90\% confidence intervals obtained from 10,000 simulations. We also tested a doubly broken linear model (following C23) and found that it does not provide a statistically significant improvement over the single-break model. Finally, we examined the remaining relations for the presence of a break and found that the $L_{\rm X}^{\rm PSR}$-$B_{\rm lc}$ and $L_{\rm X}^{\text{PSR}}$-$E_{\rm pc}$ relations also favor a broken linear fit at the $4.3\sigma$ level.

\begin{table}
\centering
\caption{Emission properties displaying a significant correlation with the spin parameter combination $\log (P^{\alpha}\dot{P})$, and their corresponding best-fit linear function parameters and their 90\% confidence intervals}
\label{tab5}
\scriptsize{
\begin{tabular}{l|ccc}
\hline
Properties & $\alpha$ & $a$ & $b$ \\ \hline
$L_{\rm X}^{\rm {PSR}}$	&	$-3.69_{-0.89}^{+0.70}$	&	$0.79_{-0.09}^{+0.08}$	&	$39.37_{-1.26}^{+0.48}$	\\
$L_{\rm BB}$	&	$-1.34_{-2.46}^{+1.34}$	&	$0.79_{-0.23}^{+0.55}$	&	$41.01_{-3.49}^{+6.13}$	\\
$L_{\rm G}^{\rm {PSR}}$	&	$-4.98_{-7.70}^{+3.60}$	&	$0.52_{-0.14}^{+0.08}$	&	$38.75_{-1.63}^{+0.37}$	\\
$\Gamma_{\rm G}^{\rm {PSR}}$	&	$-3.25_{-0.92}^{+0.94}$	&	$0.13_{-0.01}^{+0.01}$	&	$2.63_{-0.09}^{+0.09}$	\\
$d_{\rm p}$	&	$-7.22_{-1.66}^{+3.36}$	&	$-0.042_{-0.001}^{+0.001}$	&	$0.23_{-0.01}^{+0.01}$	\\
$L_{\rm X}^{\rm {PWN}}$	&	$-1.97_{-0.34}^{+0.40}$	&	$1.98_{-0.35}^{+0.40}$	&	$54.42_{-4.00}^{+3.92}$	\\
$\Gamma_{\rm X}^{\rm {PWN}}$	&	$-2.15_{-1.31}^{+0.76}$	&	$0.42_{-0.01}^{+0.01}$	&	$6.14_{-0.07}^{+0.08}$	\\ \hline
\end{tabular}
}
\end{table}

\subsection{Correlations between the Generalized Spin Parameter and Emission Properties}
\label{sec4_2}
Since the spin-inferred parameters are assumed to be fundamental PL functions of $P$ and $\dot{P}$, we searched for an optimal combination of these two fundamental quantities that best describes each emission property:
\begin{equation}
\mathscr{E} \propto \log (P^{\alpha} \dot{P}^{\beta}),
\label{eq:eq_2}
\end{equation}
where $\mathscr{E}$ represents a given emission property. We determined $\alpha$ and $\beta$ by maximizing the statistical significance of the correlation. Note that this optimization can uniquely constrain only the ratio $\alpha/\beta$, as multiplying the entire exponent by a constant scaling factor does not alter the correlation coefficient. Consequently, we fixed $\beta = 1$ and scanned across a grid of $\alpha$ values to maximize the correlation significance. The resulting correlation trends are displayed in Figure~\ref{fig4} and the corresponding $\alpha$ values are listed in Table~\ref{tab5}.

The optimal $\alpha/\beta$ ratio spans a range between $-1$ (for $L_{\rm BB}$) and $-7$ (for $d_p$) with a large uncertainty. These empirically optimized ratios align with the range of conventional, physically motivated spin parameters: $\alpha/\beta=+1$ for $B_S$, $-1$ for $\tau_c$, $-2$ for $E_{\rm pc}$, $-3$ for $\dot{E}_{\rm SD}$, and $-5$ for $B_{\rm lc}$. However, identifying the specific spin parameters responsible for the given emission properties based solely on this ratio is challenging, because multiple combinations of spin parameters can yield a similar observed ratio. We subsequently fit the correlated $\mathscr{E}$ versus $\log (P^{\alpha} \dot{P}^{\beta})$ trends using a linear model (Equation~\ref{eq:eq_1}); the best-fit $a$ and $b$ parameters are presented in Table~\ref{tab5}. By combining $\alpha$ and $a$ from Table~\ref{tab5}, we derived the dependence of the emission properties on $P$ and $\dot{P}$, finding that these relations are broadly consistent with previous results \citep[][L08, C23]{Hsiang2021, Xu2025, Aravindaraj2026}. Notably, these optimized relations exhibit smaller scatter compared to the single-parameter correlations presented in Figure~\ref{fig2}.

\begin{figure*}[t]
    \includegraphics[width=165mm]{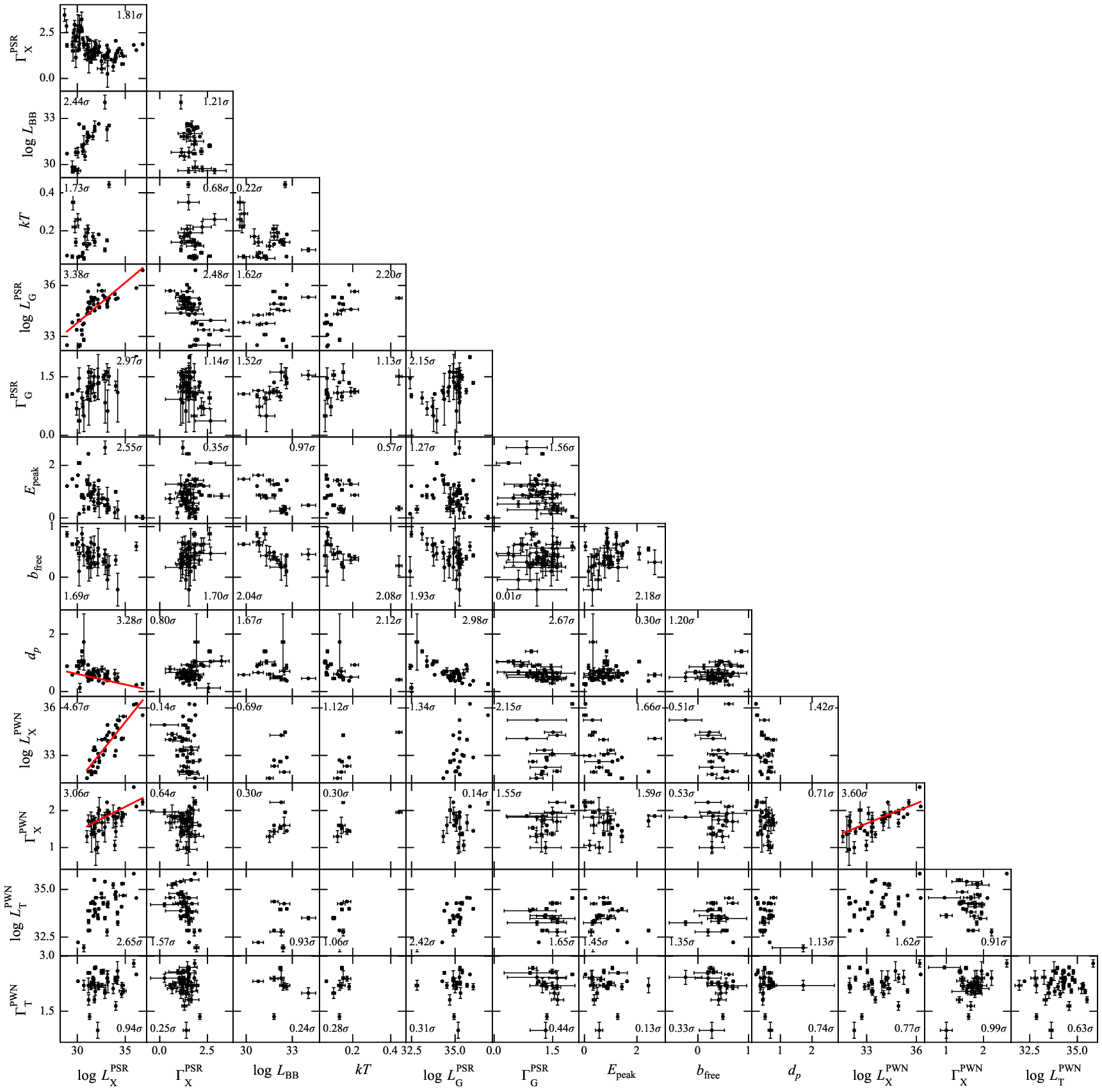}
    \caption{Scatter plots displaying pairs of emission properties, with correlation significance annotated in each panel. For pairs exhibiting a statistically significant correlation ($>3\sigma$), the best-fit linear function is indicated by a solid red line.\label{fig5}}     
\end{figure*}

Similar to the behavior observed in the $L_{\rm X}^{\rm PSR}$-$\dot{E}_{\rm SD}$ relation, the optimized $L_{\rm X}^{\rm PSR}$-$\log (P^{\alpha} \dot{P}^{\beta})$ correlation exhibits a distinct broken PL trend. We characterized this break by a change in the slope from $0.35_{-0.33}^{+0.28}$ to $1.45_{-0.36}^{+0.42}$ at $\log (P^{\alpha} \dot{P}^{\beta})=-10.33_{-1.30}^{+1.08}$.

\subsection{Correlations between Emission Properties}
\label{sec4_3}
Following previous population studies \citep[e.g.,][L08, C23]{Aravindaraj2026}, we conducted a correlation analysis between the multi-wavelength emission properties. The resulting scatter plots and correlation significances are presented in Figure~\ref{fig5}. Significant correlations are observed primarily between emission properties that are already coupled with the pulsar spin parameters, suggesting that these correlations are driven by their mutual correlations with the spin parameters (Figure~\ref{fig2}).

Similar to the trends described in Section~\ref{sec4_1}, the correlation significances for certain pairs improve when excluding outliers; for example, the $d_p$-$L_{\rm G}^{\rm PSR}$ and $L_{\rm X}^{\rm PSR}$-$L_{\rm T}^{\rm PWN}$ pairs exhibit $\gapp 3\sigma$ correlations upon omitting PSR~J0922+0638 and PSR~J0534$+$2200, respectively. This $L_{\rm X}^{\rm PSR}$-$L_{\rm T}^{\rm PWN}$ correlation ($\approx 3\sigma$ ignoring PSR~J0534$+$2200) is intriguing given that $L_{\rm T}^{\rm PWN}$ does not correlate significantly with spin parameters. However, this correlation may result from sample selection effects, as the sub-sample with both emission properties measured differs from those used in Section~\ref{sec4_1} for spin parameter correlations.

While our results generally agree with those of the previous studies, there are minor discrepancies; e.g., we do not reproduce the significant correlation between $kT$ and $L_{\rm G}^{\rm PSR}$ ($p\approx 5\times 10^{-6}$) reported by \citet{Aravindaraj2026}. These discrepancies primarily stem from the distinct X-ray spectral models adopted for the pulsars, as well as differences in the sample selections.

\section{Discussion}
\label{sec5}
We have compiled X-ray spectral properties of 77 RPPs and their associated PWNe by systematically analyzing archival Chandra and XMM-Newton observations. This catalog provides significant updates to previous RPP and PWN catalogs that served as the foundation for earlier correlation analyses (e.g., L08, C23). By supplementing our refined X-ray measurements with Fermi-LAT and TeV catalogs, we performed a multi-band correlation study. This approach allowed us to not only validate previously established empirical relations between pulsar and nebular properties but also derive updated scaling laws. In this section, we discuss the physical implications of these updated correlations within the context of pulsar magnetospheric emission and PWN evolution.

\subsection{Analyses of X-ray Data for RPPs and Their PWNe}
\label{sec:5_1}
While our results are generally consistent with dedicated literature studies (Figure~\ref{fig1}a--e), the expanded data volume allowed us to optimize the spectral models and reduce measurement uncertainties for several sources. Moreover, this uniform reanalysis substantially updated the parameter values found in previous catalogs (Figure~\ref{fig1}f--j). 

As noted earlier (Section~\ref{sec3_2}), our spectral parameters for several sources differ from those reported in dedicated literature studies. While refined spectral modeling (e.g., PSR~J1741$-$2054) enabled by our expanded datasets accounts for some of these differences, the primary driver is variations in analysis methods, specifically the approach to pile-up mitigation. Various techniques can mitigate pile-up, such as applying the {\tt pileup} spectral model, excising the bright core, or utilizing CC mode data; each presents its own strengths and weaknesses. Nevertheless, incorporating an appropriate pile-up mitigation strategy is essential when pile-up effects are non-negligible, as demonstrated by our reanalyses, where accounting for pile-up significantly updated the spectral parameters compared to those derived without pile-up mitigation.

We note that the simple spectral models applied here (and in previous studies) may not fully capture the complex emission physics. For instance, undetected BB components could lie hidden in some heavily absorbed pulsar spectra, or X-ray spectral breaks could be present, as revealed by NuSTAR in several RPPs and PWNe. While such spectral breaks would not significantly alter our soft-band $\Gamma$ values since they typically occur at higher energies \citep[e.g., $\gtrsim5$\,keV for PWNe and $\gtrsim30$\,keV for pulsars;][]{Bamba2022, Park2025}, undetected thermal components, particularly in sources with low quality spectra, could systematically bias the best-fit pulsar parameters and thereby impact the observed correlation trends. Future, more sensitive observatories \citep[e.g., AXIS and NewAthena;][]{Reynolds2023, Cruise2025} will be essential to resolve these issues, including pile-up mitigation for bright sources.

Using this updated catalog, we conducted a multi-wavelength correlation analysis for the 77 RPP-PWN systems, quantifying the statistical significance and slopes of the observed trends. Our results firmly establish that multi-band emission properties are strongly coupled to the pulsars' spin-down parameters, confirming and refining the empirical relations suggested by earlier works \citep[e.g.,][L08, C23]{Hsiang2021, Xu2025, Aravindaraj2026}. 

A major discrepancy between our results and previous studies is the correlation between $\Gamma_{\rm X}^{\rm PSR}$ and the spin parameters (e.g., Figure~\ref{fig2} vs. C23). Although apparent trends appear in scatter plots, our weighted correlation analysis does not confirm them, because data points with low $\Gamma_{\rm X}^{\rm PSR}$ uncertainties (i.e., high weights) do not exhibit any significant trend. Therefore, further improvements in the measurements are necessary to firmly establish these correlations.

\subsection{Physical Origin of Emission-Spin Correlations}
\label{sec:5_2}
The robust correlations observed between emission properties and timing parameters are expected, as the primary energy source for these systems is the rotational energy loss (spin-down power, $\dot{E}_{\rm SD}$) of the pulsar.

In the X-ray band, thermal emission from RPPs arises from residual heat (inversely proportional to $\tau_c$) or from heating by the magnetospheric return current. Consequently, a correlation between thermal emission (e.g., $L_{\rm BB}$) and spin parameters is expected; the correlation between $L_{\rm BB}$ and $\tau_c$ may indicate an evolutionary effect, as predicted by magneto-thermal models \citep[e.g.,][]{Vigano2013}. 

Non-thermal X-ray emission from RPPs is typically theorized to arise from synchrotron processes within the magnetosphere \citep[e.g.,][]{Cheng2000}. In this scenario, the non-thermal X-ray luminosity is fundamentally governed by the particle injection rate ($\dot{N} \propto \sqrt{\dot{E}_{\rm SD}}$), the local magnetic-field strength ($B$), and the energy of the accelerated electrons ($\gamma_e m_e c^2 \propto E_{\rm pc}$). The observed strong correlation between  $L_{\rm X}^{\text{PSR}}$ and $B_{\rm lc}$, coupled with the lack of (or only weak) correlation with $B_S$, suggests that the observed non-thermal X-ray emission originates from regions near the light cylinder rather than the polar cap \citep[see also][]{Xu2025}. This is in accordance with magnetospheric outer-gap models \citep[e.g.,][]{Cheng1998,Harding2017}.

Similarly, GeV emission from RPPs is theorized to originate from the equatorial current sheet, likely just beyond the light cylinder, through synchrotron and/or curvature (synchro-curvature) radiation processes, as proposed by recent particle-in-cell (PIC) simulations \citep[e.g.,][]{Kalapotharakos2017}. Numerical simulations investigating electron acceleration and flow \citep[e.g.,][]{Vigano2015} demonstrated that synchro-curvature GeV emission scales with $\dot{E}_{\rm SD}$ and $B_{\text{lc}}$ through their mutual dependence on the parallel electric field and the bulk-emission length scale. Within these frameworks, $L_{\rm G}^{\text{PSR}}$ depends on $\dot{E}_{\rm SD}$, $B_{\rm lc}$, and $E_{\rm pc}$, which is in good agreement with our observational results.

Among the observed trends, the $L_{\rm X}^{\text{PSR}}$-$\dot{E}_{\rm SD}$ relationship exhibits a clear non-linear behavior. While C23 proposed a model with two breaks, our $F$ test favors a single-break model where the PL index hardens from $0.47_{-0.40}^{+0.27}$ to $1.83_{-0.54}^{+0.66}$ above $\dot{E}_{\rm SD}=10^{35.95_{-1.45}^{+0.94}}$\,\lumcgs. This ``upward'' break suggests that an additional physical process enhances X-ray emission at high $\dot{E}_{\rm SD}$ values. We speculate that enhanced pair creation at $\dot{E}_{\rm SD}\approx 10^{36}$\,\lumcgs, as suggested by PIC simulations \citep[][]{Kalapotharakos2017}, significantly increases the local plasma density and thereby boosts the non-thermal X-ray emission within the outer magnetosphere.

Correlations between PWN X-ray properties and pulsar spin parameters are also anticipated, given that the pulsar is the power source for the PWN. In particular, analyzing only the bright nebula allowed us to better reflect the pulsar's current energy injection. These correlations are noticeably stronger with $\dot E_{\rm SD}$ and $E_{\rm pc}$ than with other spin parameters. This trend may imply that PWN emission is primarily governed by both the total energy injection rate ($\dot{E}_{\rm SD}$) and the energy of accelerated particles ($\propto E_{\rm pc}$) in the unshocked pulsar wind. Further theoretical studies are needed to clarify their roles in shaping nebular X-ray emission. 

While the pulsar spin parameters correlate well with most multi-band luminosities, they do not show a significant correlation with $L_{\rm T}^{\rm PWN}$. This lack of correlation indicates that several physical factors likely obscure the relationships. Since TeV emission is produced via IC scattering, the local density of the external seed photon fields (e.g., the cosmic microwave background and the infrared interstellar radiation fields) is a critical variable that varies substantially across different environments in the Galactic plane. Furthermore, the high-energy electrons accelerated at the termination shock should evolve and cool to the lower energies required for IC upscattering into the TeV energies, while pulsar's spin-down power reflects the uncooled population of electrons. This radiative and dynamical cooling is governed by complex interactions with the surrounding supernova ejecta and the interstellar medium \citep[e.g.,][]{Gelfand2009}, and the strength of the PWN magnetic field. The variations in these local environmental and evolutionary effects introduce substantial scatter into the correlation trends, and the observed lack of a simple relationship reflects this complexity.

We also note that the X-ray and TeV emission properties of PWNe do not show any significant correlation (Figure~\ref{fig5}). This might be because we considered only the X-ray bright part of PWNe to estimate their X-ray properties, omitting faint extended regions. Because TeV emission also arises from a cooled population of electrons in these extended regions, our omission of this region could blur the correlation. Additionally, distinct absorption ($N_{\rm H}$) for various sources affects our selection of the bright X-ray PWN region, potentially introducing selection effects. A more thorough X-ray analysis including these faint regions may reveal an intriguing correlation between these energy bands. Future dedicated X-ray studies of a population of TeV-emitting PWNe are warranted.

\subsection{Implications for Blind Searches for Pulsations and PWN SED Modeling}
\label{sec:5_3}
The best-fit empirical functions derived in this work \citep[Tables~\ref{tab4} and \ref{tab5}; see also][L08, C23]{Hsiang2021,Xu2025,Aravindaraj2026} provide a practical tool for estimating the underlying spin parameters of pulsar candidates where pulsations have not yet been detected. These empirical relations are particularly valuable for guiding blind pulsation searches and constraining injection parameters in PWN studies. 

The $L_{\rm X}^{\text{PSR}}$-$\dot{E}_{\rm SD}$ trend, which exhibits low scatter, allows for an initial estimation of $\dot{E}_{\rm SD}$ ($\propto \dot{P}/P^3$) based on the measured X-ray luminosity. Our generalized relation $L_{\rm X}^{\rm PSR} \propto \dot{P}/P^{3.69}$ provides lower scatter, and applying a broken linear fit reduces the scatter further. While these scaling relations do not independently break the degeneracy between $P$ and $\dot{P}$, they can significantly constrain the parameter space from a two-dimensional grid to a narrow, nearly one-dimensional locus. Moreover, combining multiple correlation trends (if available) could break the parameter degeneracy, further narrowing down the $P$-$\dot P$ space. If a $L_{\rm X}^{\text{PSR}}$ measurement is unavailable for a given candidate, other multi-band trends can be utilized.

Similarly, the correlations between $L_{\rm X}^{\text{PWN}}$ and the timing parameters can provide important inputs for PWN SED modeling for systems where the energy source (i.e., pulsar) remains unidentified. Specifically, $\dot{E}_{\rm SD}$ and $\tau_c$ define the total energy budget and the dynamical evolutionary stage of the nebula, respectively. These parameters are essential for modeling the observed synchrotron (X-ray) and IC (TeV) emission components, enabling a more reliable characterization of particle acceleration efficiency, average magnetic-field strengths, and particle flow dynamics within the PWN.

Previous studies suggested that the luminosity ratio $L_{\rm X}^{\text{PWN}}/L_{\rm T}^{\text{PWN}}$ is correlated with $\tau_c$ \citep[][]{Kargaltsev2013} or with the PWN age inferred from SED modeling \citep[][]{Zhu2018}. While this luminosity ratio has been used as an observational proxy for the nebular age \citep[e.g.,][]{Park2023a}, our study indicates that the $L_{\rm X}^{\text{PWN}}/L_{\rm T}^{\text{PWN}}$-$\tau_c$ correlation is likely a secondary effect induced by the $L_{\rm X}^{\text{PWN}}$-$\tau_c$ correlation. Therefore, utilizing the direct $L_{\rm X}^{\text{PWN}}$-$\tau_c$ scaling relation for age estimation is more desirable due to its lower scatter. Similarly, the reported correlation between $L_{\rm X}^{\text{PWN}}/L_{\rm T}^{\text{PWN}}$ and the model-inferred PWN age might also be driven by the $L_{\rm X}^{\text{PWN}}$-$\tau_c$ correlation, though further dedicated SED modeling across the population is necessary to confirm this.

We should note, however, that our analysis used only the bright regions of PWNe to characterize their emission properties. Moreover, PWN spectra exhibit complex spatial variability \citep[e.g.,][]{Kargaltsev2017} that our simple PL model cannot fully capture. Consequently, future population studies employing a multi-zone SED model to parameterize this complex spatial variability are warranted to reveal more robust multi-wavelength correlation results.

\section{Summary and Conclusions}
\label{sec6}
Multi-wavelength correlations between spin and emission properties are crucial for understanding the complex particle dynamics spanning the pulsar magnetosphere, the unshocked pulsar-wind region, and the surrounding PWNe. While this work focused on a basic correlation study, more complex multivariate correlation analyses utilizing larger sample sizes and theoretical modeling in the future may provide a deeper physical understanding of the interplay between RPPs and PWNe.

\begin{acknowledgments}
We thank the anonymous referee and the Statistics Editor for their constructive comments.
H.J. acknowledges support from Basic Science Research Program through the National Research Foundation of Korea (NRF) funded by the Ministry of Education (RS-2025-25408079). C.K. acknowledges support from Basic Science Research Program through the National Research Foundation of Korea (NRF) funded by the Ministry of Education (RS-2025-25406195). This research was supported by the National Research Foundation of Korea (NRF) grant funded by the Korean Government (MSIT) (RS-2023-NR076359). This paper employs a list of Chandra datasets, obtained by the Chandra X-ray Observatory, contained in Chandra Data Collection\dataset[DOI: 10.25574/cdc.723]{https://doi.org/10.25574/cdc.723}.
\end{acknowledgments}


\facilities{CXO, XMM}
\software{
XSPEC \citep[v12.14.1;][]{a96},
HEAsoft \citep[v6.34;][]{heasarc2014},
CIAO \citep[v4.18;][]{CIAO2013},
XMM-SAS \citep[22.1.0;][]{xmmsas14},
}

\bibliography{references}{}
\bibliographystyle{aasjournalv7}

\end{document}